\documentclass[aps,groupaddress,superscriptaddress,reprint,amsmath,amssymb,graphicx]{revtex4-2}
\usepackage{adjustbox}
\usepackage{graphicx}
\usepackage{physics}
\usepackage{bm}
\usepackage{cancel}
\usepackage{bbold}
\usepackage{tabularx}
\usepackage{booktabs}
\usepackage{xcolor}
\usepackage{comment}
\usepackage{xcolor}
\usepackage[normalem]{ulem}
\usepackage{graphicx}% Include figure files
\usepackage{dcolumn}% Align table columns on decimal point
\usepackage{bm}% bold math

\let\ulemsout\sout
\renewcommand{\sout}[1]{{\color{red}\ulemsout{#1}}}
\begin{document}
\title{Resource competition and environmental filtering in microbial communities are shaped by the geometry of growth responses}
%\title{The geometry of growth response shapes species competition for resources, environmental filtering and abundances correlations in microbial communities
%\newc{Better title?}}
%Environmental heterogeneity shapes species competition for resources, growth responses, and abundance correlations in microbial communities
% --- Authors ---
\author{Roberto Corral-L\'opez}
\thanks{These authors contributed equally to this work.}
\affiliation{Departamento de Electromagnetismo y F{\'\i}sica de la Materia and Instituto Carlos I
de F{\'\i}sica Te{\'o}rica y Computacional. Universidad de Granada. E-18071, Granada, Spain}
\affiliation{Department of Cellular, Computational and Integrative Biology, University of Trento, Trento, Italy}
\affiliation{Department of Medical and Life Sciences, Universitat Pompeu Fabra, Barcelona, Spain}

\author{Matteo Sireci}
\thanks{These authors contributed equally to this work.}
\affiliation{Laboratoire de Physique de l’Ecole Normale Supérieure, CNRS, PSL University, Sorbonne Université and Université de Paris, 75005 France}

\author{Jacopo Grilli}
\affiliation{Quantitative Life Sciences, The Abdus Salam International Centre for Theoretical Physics, 
34151 Trieste, Italy}

\author{Miguel A. Mu\~noz}
\affiliation{Departamento de Electromagnetismo y F{\'\i}sica de la Materia and Instituto Carlos I
de F{\'\i}sica Te{\'o}rica y Computacional. Universidad de Granada. E-18071, Granada, Spain}

\date{\today}

\begin{abstract}
Microbial abundance correlations reflect both resource competition and shared environmental forcing, complicating the inference of interactions from abundances. Here, we develop a stochastic consumer–resource model with fluctuating resource inflows and use time-scale separation to obtain an analytically tractable effective description of species abundances. Near stable coexistence, we derive a general expression for abundance covariances and correlations in communities of arbitrary size, connecting the geometry of growth responses in resource space to the excitation and relaxation of collective eigenmodes. For two species, this framework yields a compact geometric criterion predicting correlation signs from the balance between competitive relaxation and shared environmental forcing. We show how heterogeneity in mean inflows, fluctuation amplitudes, and resource preferences shapes this balance, and identify conditions under which relaxation and forcing share a common modal basis, decoupling collective modes. Purely competitive communities can exhibit positive correlations when shared environmental forcing dominates. In a symmetric example with private and shared resources, correlation magnitudes decay with preference distance, qualitatively consistent with empirical patterns of decay with ecological or phylogenetic distance. This mechanism also extends to multispecies communities with a structured resource-guild architecture, where shared fluctuations can drive coherent collective responses. Our results provide a mechanistic basis for interpreting microbial abundance correlations and show how environmental variability can confound interaction inference. Positive co-abundance alone does not establish mutualism or commensalism.
\end{abstract}

\maketitle

%\tableofcontents

\section{Introduction}

The assembly of microbial ecological communities and the coexistence of species are strongly shaped by resource competition~\cite{CEP}. However, in natural environments, resource supply is rarely constant: ongoing environmental variability and recurrent perturbations --- ranging from diurnal light cycles to fluctuations in nutrient input --- continually reshape the type and amount of resources that organisms have access to~\cite{Nguyen, Kroeker, Cabrerizo}. This interplay between resource competition and environmental variability 
is increasingly recognized as important, in particular for identifying species traits and functional groups ~\cite{good_consumer_resource,crocker2025timescale, chen2025inferring}. However, how these two ecological forces jointly shape microbial-community fluctuations still remains poorly understood.

At the same time, the increasing availability of large-scale metagenomic datasets spanning diverse biomes has revealed that 
species abundances fluctuate over several orders of magnitude, underscoring the central role of environmental variability. Importantly, these fluctuations display reproducible statistical regularities across different biomes, often referred to as macroecological patterns~\cite{ji2020macroecological,shoemaker2017macroecological,Grilli,Sireci-PNAS}. The reproducibility of these patterns suggests that variability in ecological data should be viewed not merely as unstructured noise, but as a potential source of information about underlying ecological processes.

However, statistical and macroecological patterns  may not map uniquely to a single ecological process~\cite{Connolly,Aguilar2026,Mallmin}. Different mechanisms can give rise to the same statistical signature. For instance, both neutral and non-neutral models can reproduce empirical species-abundance distributions (SADs)~\cite{Pacala}.

An example of this general problem concerns how to interpret pairwise abundance correlations between species~\cite{Faust2016}. Species with similar ecological strategies are often limited by the same factors, yet under fluctuating conditions it is not obvious how ecological similarity should translate into correlations. On the one hand, if species are limited by the same nutrients, one might expect negative correlations due to competition. On the other hand, if the shared limiting factors themselves fluctuate, one might instead expect positive correlations driven by a common response, also known as environmental filtering. Indeed, various analyses of ecological models have shown that both positive and negative correlations can emerge from competition for fluctuating resources~\cite{good_consumer_resource, Sireci-PNAS}. 
Recent work has shown that equal-time abundance correlations need not directly reflect interaction strength: they can instead be shaped by shared environmental responses, nonequilibrium dynamics, proximity to instability, and mismatches between environmental response and competitive similarity
\cite{Sireci-PNAS,crocker2025timescale,chen2025inferring,
camacho2024nonequilibrium,calvo2026microbiomeassociationdiversityreflects,
goldberg2026A,goldberg2026B}.
What remains lacking is a unified resource-level framework that predicts both the sign and magnitude of these correlations and explains how environmental forcing and competitive relaxation propagate through collective community modes. Here, we develop such a complementary resource-space and eigenmode formulation.

To bridge this gap, we develop a stochastic extension of the classical consumer–resource model that incorporates environmental variability through stochastic resource inflows~\cite{MacArthur,good_consumer_resource,crocker2025timescale,goldberg2026A}. Using a time-scale separation procedure, we integrate out the fast resource dynamics and derive an effective abundance-only model with state-dependent stochastic forcing. We validate this approximation numerically and identify its regime of applicability. Linearizing the effective dynamics around a stable interior coexistence state then yields a Lyapunov equation and
an expansion of the stationary abundance covariance in relaxation eigenmodes that applies to communities of arbitrary dimension.

For two-species communities, we solve the covariance problem explicitly and obtain a geometric criterion for the sign of pairwise correlations, building on recent geometric perspectives on consumer-resource theory~\cite{goyal2025universal}. The criterion involves two complementary structures in resource space: depletion-weighted preference vectors, whose overlaps encode competition, and environmental-response vectors, whose overlaps encode shared environmental forcing. 
Correlations arise from the balance between these two ecological forces, which is determined by heterogeneity in mean inflows, fluctuation amplitudes, and resource preferences. 
We identify conditions under which competitive relaxation and environmental forcing align at the operator level, decoupling collective modes and simplifying the correlation structure.
This framework explains how purely competitive communities can display positive correlations when shared environmental forcing dominates and explains why, in certain cases, correlations decay with distance in resource-preference space, consistent with empirical patterns~\cite{Sireci-PNAS}. Finally, in multispecies communities with resource-guild structure we show that the two-species criterion correctly anticipates the predominant sign of pairwise correlations in the systems considered here, suggesting that the balance between shared environmental forcing and resource-mediated competition remains a useful guide to correlation signs in larger communities. Overall, our framework provides a mechanistic basis for interpreting correlation patterns in microbial time series, with implications for ecological inference in microbiomes and beyond~\cite{Sireci-PNAS,CamachoPNAS, chen2025inferring, lopez, calvo2026microbiomeassociationdiversityreflects, peris2026least}.

\section{Model definition}

To investigate how resource-mediated competition and environmental fluctuations jointly shape species-abundance correlations, we consider a stochastic consumer--resource model in which $N$ microbial species consume $S$ resources subject to fluctuating supply.  We focus on a chemostat-like setting, in which nutrients are continuously supplied  and removed. %This controlled, open-flow environment facilitates both analytical treatment and mechanistic understanding.

The coupled dynamics of microbial abundances and resource concentrations are described by:
\begin{eqnarray}
\frac{dx_i}{dt} &=& x_i\left(\sum_{\alpha=1}^{S} r_i^{\alpha} R_{\alpha} - \delta_i\right), \label{eq:SCR1} \\
\frac{dR_{\alpha}}{dt} &=& \lambda_{\alpha} - \mu_{\alpha} R_{\alpha} - \gamma R_{\alpha}\sum_{i=1}^{N} r_i^{\alpha} x_i + \omega_{\alpha}\xi_{\alpha}(t), \label{eq:SCR2}
\end{eqnarray}
where $x_i$ denotes the abundance of species $i$ (so that $\mathbf{x}$ is the $N$-dimensional vector of abundances), while $R_{\alpha}$ denotes the concentration of resource $\alpha$ (and $\mathbf{R}$ is the  $S$-dimensional vector of resource concentrations). The non-negative coefficients $r_i^{\alpha}$ encode species' resource preferences, so that species $i$ grows proportionally to the resource-dependent input $\sum_{\alpha} r_i^{\alpha} R_{\alpha}$, and it is reduced by dilution/death at rate $\delta_i$. Resources enter the chemostat at mean inflow rates $\lambda_{\alpha}$, are removed at rates $\mu_{\alpha}$, and depleted by consumption. The parameter $\gamma$ sets the overall strength of resource uptake per unit of growth, and corresponds to the inverse biomass yield.
Finally, environmental variability is incorporated through rapid fluctuations in resource inflow around their mean values $\lambda_{\alpha}$, represented by the additive term $\omega_{\alpha}\xi_{\alpha}(t)$, where  $\xi_{\alpha}(t)$ are standardized Gaussian white noises,
\begin{equation}
    \langle \xi_{\alpha}(t) \rangle = 0, ~~~ 
\langle \xi_{\alpha}(t)\xi_{\beta}(t') \rangle= \delta_{\alpha\beta}\delta(t-t'),
\label{eq:WhiteNoiseMain}
\end{equation}
and $\omega_{\alpha}$ are the corresponding amplitudes. In the simulations, an abundance or concentration that a discrete integration step would render negative is reset to zero. The numerical methods, together with a quantitative assessment of this regime, are given in the Supplemental Material (SM).
\section{Results}
\subsection{Competition and environmental fluctuations jointly shape species correlations }
\begin{figure}
\centering
	\includegraphics{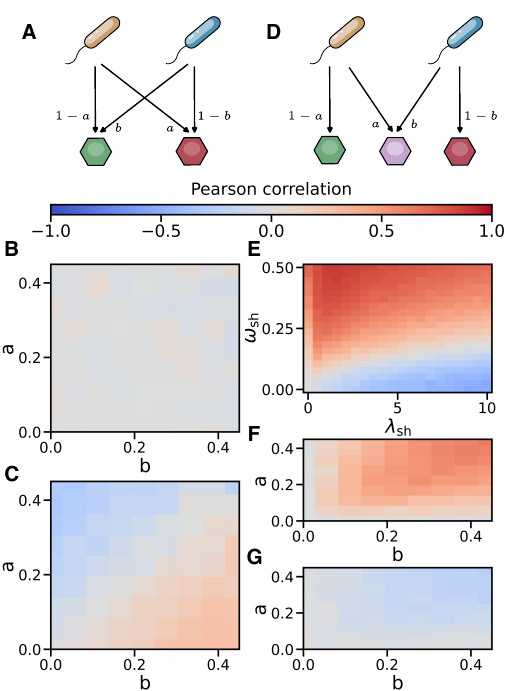}
    \caption{\textbf{Correlation structure varies with preferences and resource parameters.} All correlations shown are Pearson coefficients, Eq.~(\ref{eq:pearson}), measured in simulations of Eqs.~(\ref{eq:SCR1})--(\ref{eq:SCR2}).
    \textbf{A} Schematic representation of species' resource preferences for the two-species, two-resource case, with $\mathbf{r}_1=(1-a,\,a)$ and $\mathbf{r}_2=(b,\,1-b)$.
    \textbf{B--C} Pearson correlation between species abundances as a function of preference parameters for the model in (A), under (B) symmetric resource fluctuations, $\boldsymbol{\omega}=(0.5,\,0.5)$, and (C) asymmetric fluctuations, $\boldsymbol{\omega}=(0.5\,0.25)$. The resource inflow rates are fixed at $\boldsymbol{\lambda}=(5, 5)$, and all other parameters are set to unity.
    \textbf{D} Schematic representation of species' resource preferences for the two-species, three-resource case, with $\mathbf{r}_1=(1-a,\,a,\,0)$ and $\mathbf{r}_2=(0,\,b,\,1-b)$.
    \textbf{E--G} Pearson correlation for the model in (D). (E) Correlation as a function of the fluctuation amplitude $\omega_\mathrm{sh}$ and inflow rate $\lambda_\mathrm{sh}$ of the shared resource, with $\boldsymbol{\omega}=(0.1,\,\omega_\mathrm{sh},\,0.1)$, $\boldsymbol{\lambda}=(3,\,\lambda_\mathrm{sh},\,3)$ and $a=b=1/2$. (F--G) Correlation as a function of preference parameters in two asymmetric cases: $\boldsymbol{\omega}=(0.1,\,0.3,\,0.1)$ (F) and $\boldsymbol{\omega}=(0.1,\,0.01,\,0.1)$ (G) with $\boldsymbol{\lambda}=(3,\,3,\,3)$. All other parameters are set to unity.}
\label{fig:1}
\end{figure}
To study how environmental fluctuations shape interspecies correlations, we numerically integrate the model defined by Eqs.~(\ref{eq:SCR1})--(\ref{eq:SCR2}) to stationarity (see the SM for numerical details) and compute the temporal Pearson correlation between species abundances,
\begin{equation}
\label{eq:pearson}
    \rho_{ij}
    =
    \frac{
        \left\langle
        \left(x_i-\bar{x}_i\right)
        \left(x_j-\bar{x}_j\right)
        \right\rangle
    }{
        \sigma_i\sigma_j
    },
\end{equation}
where
$\bar{x}_i=\langle x_i\rangle$
and
$\sigma_i=\sqrt{\langle (x_i-\bar{x}_i)^2\rangle}$
denote, respectively, the stationary mean abundance and standard deviation of species $i$, with $\langle\cdot\rangle$ indicating a time average in the stationary regime.

For clarity, we first explore numerically the dynamics of a two-species community in two elementary setups. %In subsequent sections, we complement these numerical results with analytical predictions. 
\begin{figure}
\centering
	\includegraphics{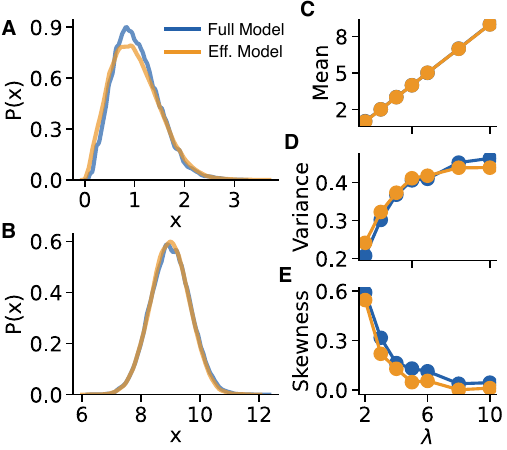}
    \caption{\textbf{The effective theory reproduces species-abundance statistics.}
    \textbf{A--B} Stationary abundance distributions for two values of the resource inflow rate, (A) $\lambda=2$ and (B) $\lambda=10$, in the one-species, one-resource case. Simulations of the full model in Eqs.~(\ref{eq:SCR1})--(\ref{eq:SCR2}) are compared with simulations of the effective model under the Stratonovich prescription, Eq.~(\ref{eq:Approx1-one-species}).  
    \textbf{C--E} Stationary mean (C), variance (D), and skewness (E) as functions of $\lambda$, comparing simulations of the full model with simulations of the effective model, Eq.~(\ref{eq:Approx1-one-species}), whose exact stationary density is Eq.~(\ref{eq:pa1st}). Parameters are $(\omega,\delta,\mu,\gamma)=(1,1,1,1)$.}
\label{fig:2}
\end{figure}
\subsubsection{Two resources}
In the first setup, the two-species community consumes two resources, and the species' preference vectors are parameterized as
\begin{equation}
    \mathbf{r}_1=(1-a,\,a),
    \qquad
    \mathbf{r}_2=(b,\,1-b),
\end{equation}
so that, when $a$ and $b$ are small, species 1 primarily consumes resource 1, while species 2 primarily consumes resource 2 (Fig.~\ref{fig:1}A). When the two resources have equal inflow and fluctuation parameters, $\lambda_1=\lambda_2$ and $\omega_1=\omega_2$, the species correlation is found to vanish, $\rho_{12}=0$ (Fig.~\ref{fig:1}B).

Once environmental heterogeneity is introduced, for instance, through $\omega_1>\omega_2$, the sign of the correlation depends on the relative values of $a$ and $b$ (Fig.~\ref{fig:1}C): it is positive for $b>a$ and negative for $b<a$. This behavior can be anticipated by examining the  aggregate preference vector,
\begin{equation}
\label{eq:aggregatepreference}
    \mathbf{r}_1+\mathbf{r}_2
    =
    (1-a+b,\,1-b+a) \ .
\end{equation}
When $b>a$, resource 1, which fluctuates more strongly in this example,  has the larger aggregate preference weight, enhancing the contribution of shared environmental responses relative to competition. Conversely, when $a>b$, the more strongly fluctuating resource  has the smaller aggregate preference weight, and competitive relaxation dominates the covariance. Finally, along $a=b$ (excluding the degenerate point $a=b=1/2$), the two contributions cancel, yielding zero correlation. %The analytical origin of this cancellation is established below.

\subsubsection{Three resources}
We next consider two species consuming three resources, with preference
vectors
\begin{equation}
    \mathbf r_1=(1-a,a,0),
    \qquad
    \mathbf r_2=(0,b,1-b),
\end{equation}
so that each species has access to one private resource while competing for a shared resource (Fig.~\ref{fig:1}D).   We first consider the symmetric case $a=b=1/2$ and explore the interplay between the inflow rate $\lambda$ and the fluctuation amplitude $\omega$ of the shared resource (Fig.~\ref{fig:1}E).  When fluctuations of the shared resource are weak, competitive relaxation dominates and the species are negatively correlated. As fluctuations in the shared resource increase, the  shared environmental response strengthens and eventually yields positive correlations. This transition is jointly controlled by $\lambda$ and $\omega$: the higher the shared-resource inflow rate $\lambda$, the larger the fluctuation amplitude $\omega$ required for shared environmental forcing to overcome competitive relaxation. We next vary the preference parameters $a$ and $b$ while keeping the environmental parameters fixed (Figs.~1F--G). When fluctuations of the shared resource are stronger than those of the private resources (Fig.~1F), increasing both species' reliance on the shared resource generates increasingly positive correlations. Conversely, when the shared resource fluctuates weakly (Fig.~1G), greater overlap in resource use strengthens the negative correlations generated by competition. Thus, the same increase in resource-preference overlap can produce opposite correlation patterns depending on which resources dominate the environmental fluctuations.

\subsection{Effective abundance dynamics via time-scale separation  }

To gain analytical insight, we extend the classical time-scale separation approach, which assumes that resource dynamics relax much faster than microbial abundances~\cite{MacArthur}, to this stochastic setting. For fixed abundances, the relaxation rate of resource $\alpha$ in Eq.(\ref{eq:SCR2}) is
\begin{equation}
\label{eq:resource-relaxation-rate}
h_{\alpha}(\mathbf{x})
=
\mu_{\alpha}
+
\gamma\sum_{i=1}^{N}r_i^{\alpha}x_i .
\end{equation}
As shown in detail in Appendix \ref{app:eff}, the effective description is justified in the regime of moderate environmental fluctuations and strong separation between resource and abundance timescales. Around a stable coexistence state, the linearized effective dynamics provide the leading-order adiabatic reduction when resource relaxation is much faster than that of all collective abundance modes. On the one hand, the relaxation time of resource $\alpha$ at the deterministic coexistence state $\mathbf{x}^{\ast}$ is $\tau^\mathrm{res}_{\alpha}=h_{\alpha}^{-1}(\mathbf{x}^{\ast})$. On the other hand,  small abundance perturbations around this state can be decomposed into collective modes whose amplitudes decay as $e^{-\theta_k t}$. We therefore define the relaxation time of the $k$-th abundance mode as $\tau_k^{\mathrm{abd}}\equiv\theta_k^{-1}$. The relaxation rates $\theta_k$ are the eigenvalues of the relaxation matrix of the linearized abundance dynamics, derived explicitly in Sec.~\ref{sec:linear-response}. The time-scale separation is then controlled by the adiabatic parameter (see Appendix A):
\begin{equation}
\label{eq:epsilon}
    \epsilon
    \;\equiv\;\frac{ \max_\alpha \tau^{res}_{\alpha}}{\min_k \tau^{abd}_{k}}\ll 1.
\end{equation}
Motivated by this controlled local reduction, we use the corresponding nonlinear quasi-steady approximation: 
\begin{equation}
\label{eq:StationaryR}
R_{\alpha}(t)
\simeq
\frac{
\lambda_{\alpha}
+
\omega_{\alpha}\xi_{\alpha}(t)
}{
h_{\alpha}(\mathbf{x})
} .
\end{equation}
This expression is understood as a coarse-grained representation of the resource contribution to abundance dynamics on time scales longer
than resource relaxation. Notably, to leading order, this result coincides with the heuristic quasi-steady-state approximation obtained by setting $dR_{\alpha}/dt\simeq 0$ in Eq.~(\ref{eq:SCR2}). Substituting this expression into the species dynamics, Eq.~(\ref{eq:SCR1}), yields the effective abundance dynamics
\begin{equation}
\label{eq:Approx1-separated}
\frac{dx_i}{dt}
=
x_i
\left(
\sum_{\alpha=1}^{S}
\frac{
r_i^{\alpha}\lambda_{\alpha}
}{
h_{\alpha}(\mathbf{x})
}
-
\delta_i
\right)
+
x_i
\sum_{\alpha=1}^{S}
\frac{
r_i^{\alpha}\omega_{\alpha}
}{
h_{\alpha}(\mathbf{x})
}
\xi_{\alpha}(t).
\end{equation}
We interpret the resulting multiplicative noise in the Stratonovich sense, consistent with the white-noise limit of rapidly fluctuating environmental forcing.

 To illustrate the effective dynamics and test the approximation, we consider one species consuming one resource. With the preference normalized to $r=1$, we have $h(x)=\mu+\gamma x$, and Eq.~(\ref{eq:Approx1-separated}) reduces to
\begin{equation}
\label{eq:Approx1-one-species}
\frac{dx}{dt}
=
x
\left(
\frac{\lambda}{h(x)}
-
\delta
\right)
+
x
\frac{\omega}{h(x)}
\xi(t).
\end{equation}
In this setting, as shown in Appendix \ref{app:eff}, the adiabatic parameter Eq.~(\ref{eq:epsilon}) reads:
\begin{equation}
    \label{eq:epsilon-simple}
    \epsilon=
    \frac{\delta^2(\lambda-\mu\delta)}{\lambda^2}
    %\approx\frac{\delta^{2}}{\lambda},
\end{equation}
indicating that the elimination is accurate when inflow rates are large compared with dilution and death.

The associated  Fokker--Planck equation yields the zero-current stationary probability density 
\begin{eqnarray}
\label{eq:pa1st}
P_{\rm st}(x)&=& \frac{1}{Z}\,\big(\mu+\gamma x\big)\;x^{\,\nu-1}
e^{-\frac{\gamma x}{\omega^{2}}\Big(\gamma\delta x - 2\lambda + 4\delta\mu\Big)},
\end{eqnarray}
where $\nu \equiv \frac{2\mu(\lambda-\delta\mu)}{\omega^{2}}$ and $Z$ is a normalization constant (see Appendix~\ref{app:one-species-density}). The condition $\lambda>\delta\mu$ ensures integrability at $x=0$ and coincides with the existence condition for a positive deterministic equilibrium. Figure~\ref{fig:2} shows that the effective dynamics, whose stationary density is Eq.~(\ref{eq:pa1st}), reproduces the stationary abundance distribution of the full model, with the quality increasing with $\lambda$, as anticipated by Eq.~(\ref{eq:epsilon-simple}).  Notably, the skewness of the distribution decreases as $\lambda$ increases, revealing two environmental regimes: for low $\lambda$, the stationary distribution is strongly right-skewed, whereas for larger $\lambda$, it approaches a Gaussian distribution.
\begin{figure*}
\centering\includegraphics[width=\textwidth]{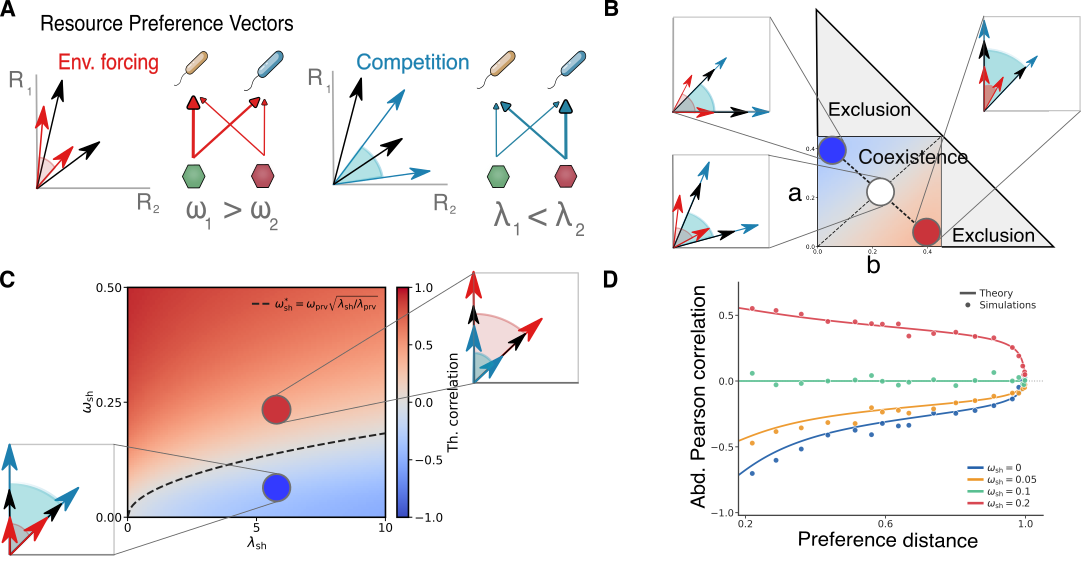}
\caption{\textbf{Correlations are determined by the geometry of deterministic depletion and environmental response.}
\textbf{A} Schematic representation of the bare preference vectors $\mathbf r_i$ (black), depletion-weighted preference vectors $\boldsymbol{\ell}_i^*$ (blue), and environmental-response vectors $\mathbf d_i^*$ (red) in resource space. The two weighted vectors are obtained from the same bare preferences but emphasize resource directions differently: $\boldsymbol{\ell}_i^*$ weights each resource according to its mean supply and effective depletion and therefore determines how strongly species compete through that resource, whereas $\mathbf d_i^*$ weights each resource according to the amplitude of its environmental fluctuations and therefore determines how strongly that resource drives the species stochastically. When the two weightings are proportional across resources, $\mathbf d_i^*$ and $\boldsymbol{\ell}_i^*$ are parallel and competition and environmental forcing emphasize the same directions in resource space; otherwise, the two geometries are misaligned.
\textbf{B} Theoretical correlations in the two-species, two-resource case as a function of the preference parameters $\mathbf r_1=(1-a,a)$ and $\mathbf r_2=(b,1-b)$ for the asymmetric scenario $\boldsymbol{\omega}=(0.5,0.25)$ and $\boldsymbol{\lambda}=(5,5)$, the theoretical counterpart of Fig.~\ref{fig:1}C. Insets illustrate representative positive-, zero-, and negative-correlation regimes. Geometrically, the red environmental-response vectors quantify how similarly the two species are driven by resource fluctuations, whereas the blue depletion-weighted preference vectors quantify their competitive overlap. 
At fixed vector magnitudes, closer alignment of the red
environmental-response vectors favors positive covariance,
whereas closer alignment of the blue depletion-weighted
vectors favors negative covariance. The actual sign follows
from the full balance of overlaps and magnitudes in
Eq.~(\ref{eq:cov2}).
\textbf{C} Two species, three resources. Theoretical Pearson
correlation as a function of the inflow rate $\lambda_{\rm sh}$ and
fluctuation amplitude $\omega_{\rm sh}$ of the shared resource, with
$\boldsymbol{\lambda}=(3,\lambda_{\rm sh},3)$ and
$\boldsymbol{\omega}=(0.1,\omega_{\rm sh},0.1)$; this is the
theoretical counterpart of Fig.~\ref{fig:1}E. The dashed curve marks
the zero-correlation boundary, where shared environmental forcing and competitive relaxation exactly balance.
\textbf{D} Pearson correlation as a function of preference distance, Eq.~(\ref{eq:preference_distance_symmetric}), obtained from simulations (symbols) and theory (solid lines) for several values of $\omega_{\mathrm{sh}}$, with $\boldsymbol{\lambda}=(3,\,3,\,3)$ and $\boldsymbol{\omega}=(0.1,\,\omega_{\mathrm{sh}},\,0.1)$. In this exchange-symmetric architecture, competitive relaxation and environmental forcing are aligned in the broader, operator-level sense: although the individual depletion-weighted and environmental-response vectors need not be parallel, the corresponding operators share the same coordinated and differential collective modes. As a result, environmental forcing does not mix distinct relaxation modes, and changing the relative strength of shared-resource fluctuations shifts the correlation cleanly from negative through zero to positive values. Theoretical correlations are the Pearson coefficients defined in Eq.~(\ref{eq:pearson_th}), computed from the stationary covariance solving Eq.~(\ref{eq:lyapunov}) at the deterministic coexistence state; simulated correlations are computed from Eq.~(\ref{eq:pearson}). All other parameters are set to unity.}
\label{fig:3}
\end{figure*}

\subsection{Species correlations reflect the geometric balance between resource-mediated competition and shared environmental forcing }

\subsubsection{Depletion-weighted preference and environmental-response vectors define the growth-response geometry}

To introduce the resource-space geometry underlying the effective
dynamics in Eq.~(\ref{eq:Approx1-separated}), we consider its deterministic and stochastic components
separately. The deterministic part of the per-capita growth rate of species $i$ is
\begin{equation}
\label{eq:Lambda}
    \Lambda_i(\mathbf{x})
    \equiv
    \sum_{\alpha=1}^{S}
    \frac{r_i^\alpha\lambda_\alpha}
         {h_\alpha(\mathbf{x})}
    -\delta_i.
\end{equation}
Because $h_\alpha(\mathbf{x})$ increases with the abundance of every
species that consumes resource $\alpha$, the effect of species $j$ on
the per-capita growth of species $i$ is
\begin{equation}
\label{eq:derivative_Lambda}
    -\frac{\partial\Lambda_i(\mathbf{x})}{\partial x_j}
    =
    \gamma
    \sum_{\alpha=1}^{S}
    \frac{r_i^\alpha r_j^\alpha\lambda_\alpha}
         {h_\alpha^2(\mathbf{x})}\equiv\gamma\,
    \boldsymbol{\ell}_i(\mathbf{x})
    \cdot
    \boldsymbol{\ell}_j(\mathbf{x}),
\end{equation}
where we have defined the depletion-weighted preference
vector $\boldsymbol{\ell}_i(\mathbf{x})$ of species $i$, with components
\begin{equation}
\label{eq:l_vector}
    \ell_i^\alpha(\mathbf{x})
    \equiv
    \frac{r_i^\alpha\sqrt{\lambda_\alpha}}
         {h_\alpha(\mathbf{x})}.
\end{equation}
Thus, the overlap between two depletion-weighted preference vectors
encodes the competitive coupling generated by their shared depletion
of resources (see Fig.\ref{fig:3}A for an illustration). We denote the corresponding matrix by
\begin{equation}
    L_{ij}(\mathbf{x})
    \equiv
    \boldsymbol{\ell}_i(\mathbf{x})
    \cdot
    \boldsymbol{\ell}_j(\mathbf{x}).
    \label{eq:L}
\end{equation}

We next characterize the stochastic component. The coefficient with
which fluctuations in the supply of resource $\alpha$ are transmitted
to the per-capita growth rate of species $i$ (see Eq.(\ref{eq:Approx1-separated})) is
\begin{equation}
\label{eq:d_vector_component}
    d_i^\alpha(\mathbf{x})
    \equiv
    \frac{r_i^\alpha\omega_\alpha}
         {h_\alpha(\mathbf{x})}.
\end{equation}
With this definition, the stochastic forcing acting on the per-capita
growth rate of species $i$ can be written as
\begin{equation}
    \eta_i(\mathbf{x},t)
    \equiv
    \sum_{\alpha=1}^{S}
    d_i^\alpha(\mathbf{x})\xi_\alpha(t).
\end{equation}
Collecting these coefficients defines the environmental-response vector
of species $i$:
\begin{equation}
    \mathbf d_i(\mathbf{x})
    =
    \left(
    d_i^1(\mathbf{x}),\ldots,d_i^S(\mathbf{x})
    \right)^T.
\end{equation}

Because fluctuations in different resources are independent,
$\langle\xi_\alpha(t)\xi_\beta(t')\rangle
=\delta_{\alpha\beta}\delta(t-t')$, the covariance of the stochastic
forcing acting on species $i$ and $j$ is
\begin{align}
    \left\langle
    \eta_i(\mathbf{x},t)\eta_j(\mathbf{x},t')
    \right\rangle
    &=
    \sum_{\alpha,\beta}
    d_i^\alpha(\mathbf{x})d_j^\beta(\mathbf{x})
    \left\langle
    \xi_\alpha(t)\xi_\beta(t')
    \right\rangle
    \nonumber\\
    &=
    \sum_{\alpha=1}^{S}
    d_i^\alpha(\mathbf{x})d_j^\alpha(\mathbf{x})
    \delta(t-t')
    \nonumber\\
    &=
    \overline D_{ij}(\mathbf{x})\delta(t-t'),
\end{align}
where
\begin{equation}
\label{eq:Dbar}
    \overline D_{ij}(\mathbf{x})
    \equiv
    \mathbf d_i(\mathbf{x})\cdot\mathbf d_j(\mathbf{x})
    =
    \sum_{\alpha=1}^{S}
    \frac{r_i^\alpha r_j^\alpha\omega_\alpha^2}
         {h_\alpha^2(\mathbf{x})}.
\end{equation}
Thus, the overlap between the environmental-response vectors of two
species determines the covariance intensity of the environmental
forcing acting on their per-capita growth rates (see Fig.    \ref{fig:3}A for an illustration).
This covariance structure follows directly from the Fokker--Planck equation associated with Eq.~(\ref{eq:effective_compact}), as shown in Appendix~\ref{app:fp-diffusion}. In particular, the corresponding diffusion matrix for total abundances has components
\begin{equation}
\label{eq:D}
D_{ij}(\mathbf{x})
=
x_i x_j\,\overline D_{ij}(\mathbf{x}).
\end{equation}

Using these definitions, the effective abundance dynamics can be written
compactly as
\begin{equation}
\label{eq:effective_compact}
    \frac{dx_i}{dt}
    =
    x_i\Lambda_i(\mathbf{x})
    +
    x_i\sum_{\alpha=1}^{S}
    d_i^\alpha(\mathbf{x})\xi_\alpha(t).
\end{equation}

Taken together, the depletion-weighted preference and
environmental-response vectors show that deterministic interactions and
stochastic forcing are shaped by related but generally distinct
vectors in resource space, creating a non-trivial geometry (see Fig.~\ref{fig:3}A for an illustration). 

\subsubsection{The geometry of growth responses determines  species-abundance correlations in linear response by exciting collective relaxation eigenmodes}
\label{sec:linear-response}
To determine how competitive couplings and environmental forcing combine
to generate abundance correlations,  we linearize Eq.~(\ref{eq:effective_compact}) around the deterministic coexistence state,
\begin{equation}
    \mathbf{x}(t)
    =
    \mathbf{x}^{\ast}
    +
    \delta\mathbf{x}(t),
\end{equation}
where $\Lambda_i(\mathbf{x}^{\ast})=0$ for every coexisting species $i$.
At leading order in the fluctuation amplitude we obtain the linear Langevin equation

\begin{equation}
\label{eq:linearized-dynamics-vector}
    \frac{d\,\delta\mathbf{x}}{dt}
    =
    -
    \mathcal{A}^{*}\,\delta\mathbf{x}
    +
    \mathcal{B}^{*}\boldsymbol{\xi}(t),
    \qquad
    \boldsymbol{\xi}(t)
    =
    \left(
    \xi_1(t),\ldots,\xi_S(t)
    \right)^{T}.
\end{equation}
The relaxation matrix is
\begin{equation}
\label{eq:relaxation-matrix}
    \mathcal{A}^*_{ij}
    =
    -
    x_i^{*}
    \left.
    \frac{\partial\Lambda_i}{\partial x_j}
    \right|_{\mathbf{x}^{*}}
    =
    \gamma x_i^{*}L^*_{ij},
\end{equation}
whereas the overlap and noise-amplitude matrices are evaluated at coexistence
\begin{equation}
\label{eq:Bstar}
 L^*_{ij}=\left[
   \boldsymbol{\ell}_i(\mathbf{x}^{*})
    \cdot
    \boldsymbol{\ell}_j(\mathbf{x}^{*})
    \right],\qquad
    \mathcal{B}_{i\alpha}^{*}
    =
    x_i^{*}
    d_i^{\alpha}(\mathbf{x}^{*}).
\end{equation}
The corresponding abundance-level diffusion matrix is therefore 
\begin{equation}
\label{eq:Dstar}
    D^{*}
    =
    \mathcal{B}^{*}
    (\mathcal{B}^{*})^{T}
    =
    X^{*}\overline D^{*}X^{*},
    \qquad
    X^{*}
    =
    \operatorname{diag}(x_1^{*},\ldots,x_N^{*}),
\end{equation}
with components
\begin{equation}
\label{eq:D*}
    D_{ij}^{*}
    =
    x_i^{*}x_j^{*}
    \left[
    \mathbf{d}_i(\mathbf{x}^{*})
    \cdot
    \mathbf{d}_j(\mathbf{x}^{*})
    \right]=x_i^{*}x_j^{*} \overline{D}^{*}_{ij}.
\end{equation}

The matrix $D^{\ast}$ quantifies the covariance intensity injected by
environmental fluctuations, whereas $\mathcal A^*$ governs how abundance
perturbations propagate and decay. 

Following standard techniques of stochastic processes \cite{Gardiner}, the stationary covariance matrix of abundance fluctuations, $\Sigma\equiv
    \left\langle
    \delta\mathbf{x}\,\delta\mathbf{x}^{T}
    \right\rangle$, can be expressed as
\begin{equation}
\label{eq:covariance-integral}
    \Sigma
    =
    \int_{0}^{\infty}
    e^{-\mathcal{A}^*t}
    D^{*}
    e^{-(\mathcal{A}^{*})^{T}t}
    \,dt,
\end{equation}
or, equivalently, the solution of the Lyapunov equation
\begin{equation}
\label{eq:lyapunov}
    \mathcal{A^*}\Sigma
    +
    \Sigma(\mathcal{A}^*)^{T}
    =
    D^{*}.
\end{equation}
Eqs.~(\ref{eq:covariance-integral}) and (\ref{eq:lyapunov}) make explicit that correlations arise from the propagation of environmentally induced fluctuations through the competition-mediated relaxation dynamics of the community.

 In the following, to compare theory with simulations, we
convert the stationary covariance matrix $\Sigma$, obtained
from Eq.~(\ref{eq:lyapunov}), into the corresponding Pearson
correlation matrix:
\begin{equation}
\label{eq:pearson_th}
    \rho^{\rm th}_{ij}
    =
    \frac{\Sigma_{ij}}{\sqrt{\Sigma_{ii}\,\Sigma_{jj}}}.
\end{equation}
Since the normalization is positive, $\rho^{\rm th}_{ij}$ and $\Sigma_{ij}$ always have the same sign, so the sign criteria derived below for the covariance apply unchanged to the correlation. %All theoretical correlations shown in the figures are computed from Eq.~(\ref{eq:pearson_th}).
When the coexistence fixed point is linearly stable, Eq.~(\ref{eq:lyapunov}) has a unique stationary solution. For communities with more than two species, however, this covariance generally does not reduce to a simple pairwise formula. Its structure can instead be understood by decomposing the relaxation operator into collective community modes.

The relaxation matrix $\mathcal{A}^*$ is  generally not symmetric in the original abundance coordinates, although it is similar to a symmetric matrix  
\begin{equation}
\label{eq:A_symmetrized}
    \widetilde{\mathcal A}^{\ast}
    =
    (X^{\ast})^{-1/2}
    \mathcal A^{\ast}
    (X^{\ast})^{1/2}
    =
    \gamma
    (X^{\ast})^{1/2}
    L^{\ast}
    (X^{\ast})^{1/2}.
\end{equation}
Consequently, $\mathcal A^*$ is diagonalizable and has real eigenvalues, which are positive for a
linearly stable coexistence state.

The right eigenvectors $\mathbf{u}_k$ of $A^*$ define the
collective relaxation eigenmodes, while the corresponding
left eigenvectors $\mathbf{w}_k$ project abundance fluctuations
onto these eigenmodes:

\begin{equation}
\label{eq:left-right-eigenvectors}
    \mathcal{A}^*\mathbf{u}_k
    =
    \theta_k\mathbf{u}_k,
    \qquad
    \mathbf{w}_k^{T}\mathcal{A}^*
    =
    \theta_k\mathbf{w}_k^{T},
    \qquad
    \mathbf{w}_k^{T}\mathbf{u}_m
    =
    \delta_{km},
\end{equation}
where the eigenvalues $\theta_k>0$ quantify the relaxation  rate of the corresponding collective abundance modes, and
$\tau_k^{\mathrm{abd}}=\theta_k^{-1}$ is the corresponding relaxation
time introduced in Eq.~(\ref{eq:epsilon}). Thus, the stationary covariance matrix can be expressed as an expansion of the covariance in the eigenmodes of the relaxation operator (see Appendix \ref{app:lyapunov-modal-solution})
\begin{equation}
\label{eq:corr_modes}
    \Sigma
    =
    \sum_{k,m}
    \frac{
    \mathbf{w}_k^{T}
    D^{*}
    \mathbf{w}_m
    }{
    \theta_k+\theta_m
    }
    \,
    \mathbf{u}_k
    \mathbf{u}_m^{T}.
\end{equation}

To describe how environmental fluctuations drive each relaxation mode,
we define the modal environmental-forcing vector. 
\begin{equation}
\label{eq:collective_env}
    \mathbf f_k
    \equiv
    \sum_i
    w_{k,i}
    x_i^{*}
    \mathbf{d}_i(\mathbf{x}^{*}).
\end{equation}
Each vector $\mathbf f_k\in\mathbb{R}^{S}$ represents, in resource space,  the environmental forcing  coupled to the $k$-th collective relaxation mode.  Using Eq.~(\ref{eq:D*}), we obtain
\begin{equation}
    \mathbf{w}_k^{T}
    D^{*}
    \mathbf{w}_m
    =
    \mathbf f_k
    \cdot
    \mathbf f_m.
\end{equation}

Then Eq.~(\ref{eq:corr_modes}) can be rewritten as 
\begin{equation}
\label{eq:corr_modes_geometric}
    \Sigma
    =
    \sum_{k,m}
    \frac{
    \mathbf f_k
    \cdot
    \mathbf f_m
    }{
    \theta_k+\theta_m
    }
    \,
    \mathbf{u}_k
    \mathbf{u}_m^{T}.
\end{equation}

Equation~(\ref{eq:corr_modes_geometric}) is our main theoretical result: it shows that \emph{covariances emerge from a continuous balance between stochastic excitation and deterministic relaxation.}  Environmental fluctuations continually displace the community from the coexistence state, and each displacement can be decomposed into collective abundance modes $\mathbf{u}_k$. The overlap $\mathbf{f}_k\!\cdot\!\mathbf{f}_m$ quantifies how strongly the same resource fluctuations jointly excite modes $k$ and $m$, while the factor $(\theta_k+\theta_m)^{-1}$ measures how long their joint contribution persists, since the product of their amplitudes decays as $\exp[-(\theta_k+\theta_m)t]$. The outer product $\mathbf{u}_k\mathbf{u}_m^{T}$ then projects this modal contribution back onto the abundances of individual species. 
Slow, strongly forced modes make larger contributions to
the covariance, while the covariance of each species pair
is determined by the signed sum of these contributions.
Terms with $k=m$ describe fluctuations within a single collective mode, while terms with $k\neq m$ capture covariance generated when the same environmental fluctuations drive distinct modes simultaneously.
\subsubsection{Correlations are not determined by resource overlap alone but by the geometric balance of ecological forces}

To gain intuition into the modal representation in Eq.~(\ref{eq:corr_modes_geometric}), we now specialize to the simplest nontrivial community: two interacting species. 
In this case, the relaxation and diffusion matrices defined in Eqs.~(\ref{eq:relaxation-matrix}) and~(\ref{eq:Dstar}) become
\begin{equation}
\label{eq:two_species_matrices}
    \mathcal A^*
    =
    \gamma
    \begin{pmatrix}
        x_1^{\ast}L_{11}^{\ast}
        &
        x_1^{\ast}L_{12}^{\ast}
        \\
        x_2^{\ast}L_{12}^{\ast}
        &
        x_2^{\ast}L_{22}^{\ast}
    \end{pmatrix},
    \;
    D^{\ast}
    =
    \begin{pmatrix}
        (x_1^{\ast})^2\overline D_{11}^{\ast}
        &
        x_1^{\ast}x_2^{\ast}\overline D_{12}^{\ast}
        \\
        x_1^{\ast}x_2^{\ast}\overline D_{12}^{\ast}
        &
        (x_2^{\ast})^2\overline D_{22}^{\ast}
    \end{pmatrix}.
\end{equation}

Solving the two-dimensional Lyapunov equation
gives the off-diagonal stationary covariance. 
\begin{equation}
\label{eq:cov2}
    \Sigma_{12}
    =
    K
    \left[
        \overline D_{12}^{\ast}
        -
        \frac{L_{12}^{\ast}}{2}
        \left(
            \frac{\overline D_{11}^{\ast}}{L_{11}^{\ast}}
            +
            \frac{\overline D_{22}^{\ast}}{L_{22}^{\ast}}
        \right)
    \right],
\end{equation}
where
\begin{equation}
    K
    =
    \frac{
        x_1^{\ast}x_2^{\ast}
        L_{11}^{\ast}L_{22}^{\ast}
    }{
        \gamma
        \left(
            x_1^{\ast}L_{11}^{\ast}
            +
            x_2^{\ast}L_{22}^{\ast}
        \right)
        \left[
            L_{11}^{\ast}L_{22}^{\ast}
            -
            (L_{12}^{\ast})^2
        \right]
    }.
\end{equation}
%This result is exact for the
%linearized effective dynamics; its application to the full stochastic
%model retains the time-scale-separation and small-fluctuation
%assumptions stated above.

For a stable coexistence state with linearly independent  depletion-weighted preference vectors,
\begin{equation}
    L_{11}^{\ast}L_{22}^{\ast}
    -
    (L_{12}^{\ast})^2
    >0,
\end{equation}
and therefore $K>0$. Since the Pearson correlation coefficient, Eq.~(\ref{eq:pearson_th}), has the same sign as $\Sigma_{12}$, the sign of the species correlation is fully determined by the balance between the two terms inside brackets in Eq.~(\ref{eq:cov2}), that represent two ecological forces.

The first term,
$ \overline D_{12}^{*}=\mathbf{d}_1(\mathbf{x}^{*})\cdot\mathbf{d}_2(\mathbf{x}^{*}),$
measures the overlap between the environmental-response vectors of the two species. It represents the positive contribution generated when both species respond similarly to fluctuations in resource supply, corresponding ecologically to environmental filtering.

The second term,
\begin{equation}
    -\frac{L_{12}^{\ast}}{2}
    \left(
        \frac{\overline D_{11}^{\ast}}{L_{11}^{\ast}}
        +
        \frac{\overline D_{22}^{\ast}}{L_{22}^{\ast}}
    \right),
\end{equation}
represents the negative contribution mediated by competition, as
$ L^*_{12}$
quantifies interspecific competitive overlap, while each ratio
$\overline D_{ii}^{*}/L^{*}_{ii}$ measures the strength of environmental forcing relative to self-limiting competitive relaxation for species $i$. Thus, competition does not simply generate negative correlations directly: it redistributes environmentally induced fluctuations through the relaxation dynamics of the coupled community.

In particular, Eq.~(\ref{eq:cov2}) shows that zero covariance occurs when
\begin{equation}
\label{eq:zero_corr_condition}
    \overline D_{12}^{*}
    =
    \frac{L^{*}_{12}}{2}
    \left(
        \frac{\overline D_{11}^{*}}{L^{*}_{11}}
        +
        \frac{\overline D_{22}^{*}}{L^{*}_{22}}
    \right).
\end{equation}

Therefore, vanishing correlation does not imply the absence of competitive coupling or shared environmental forcing. Instead, it corresponds to an exact balance between the positive contribution of shared environmental forcing and the negative contribution generated by competitive relaxation (see Fig.~\ref{fig:3}A for an illustration).

We now apply this interpretation to the two-species, two-resource system introduced in Fig.~\ref{fig:1}A and represented
geometrically in Fig.~\ref{fig:3}B. The  resource-preference vectors for species 1 and 2 are parameterized as
\begin{equation}
\label{eq:preferences_two_resources}
    \mathbf{r}_1=(1-a,\,a),
    \qquad
    \mathbf{r}_2=(b,\,1-b),
\end{equation}
and we consider the case of equal resource inflows and removal rates for the two resources
\begin{equation}
    \lambda_1=\lambda_2=\lambda,
\end{equation}
and equal species loss rates, $\delta_1=\delta_2=\delta$, but asymmetric fluctuation amplitudes,
\begin{equation}
    \omega_1>\omega_2.
\end{equation}
Under these conditions, the two resources are weighted equally in the competitive geometry but differently in the environmental-response
geometry. Substitution into Eq.~(\ref{eq:cov2}) reproduces the sign changes observed numerically in Fig.~\ref{fig:1}C and theoretically in Fig.~\ref{fig:3}B. Within the coexistence region, the correlation is positive for $b>a$ and negative for $a>b$. This asymmetry can be visualized again through the aggregate preference vector Eq.~(\ref{eq:aggregatepreference}): when $b>a$, the more strongly fluctuating resource has the larger
aggregate preference weight, thus enhancing the overlap between environmental-response vectors relative to the competitive contribution, resulting in a positive correlation  in
Eq.~(\ref{eq:cov2}). Conversely,
when $a>b$, the less strongly fluctuating resource has the larger
aggregate preference weight, and the negative contribution generated by resource-mediated competitive relaxation dominates (see Fig.~\ref{fig:3}B).

Along the diagonal $a=b$, the preference vectors are related by exchange symmetry:
\begin{equation}
    \mathbf{r}_1=(1-a,\,a),
    \qquad
    \mathbf{r}_2=(a,\,1-a).
\end{equation}
For equal inflows, equal resource removal rates, and equal species death rates, this symmetry implies
\begin{equation}
\label{eq:balance}
    x_1^{*}=x_2^{*},
    \qquad
    L^{*}_{11}=L^{*}_{22}.
\end{equation}
Moreover, the deterministic competitive and environmental-response overlaps satisfy
\begin{equation}
\label{eq:symmetric_balance}
\left(L_{11}^{*}+L_{22}^{*}\right)\overline D_{12}^{*}
=
L_{12}^{*}\left(\overline D_{11}^{*}+\overline D_{22}^{*}\right).
\end{equation}
Together with $L_{11}^{*}=L_{22}^{*}$, this identity gives
the zero-covariance condition in Eq.~(\ref{eq:zero_corr_condition}),
provided the coexistence state is stable and nondegenerate.

%Substituting Eqs.~(\ref{eq:balance}) and~(\ref{eq:symmetric_balance}) into Eq.~(\ref{eq:zero_corr_condition}) yields
%\begin{equation}
%    \Sigma_{12}=0.
%\end{equation}

Thus, even though environmental responses and deterministic competitive sensitivities are not generally aligned in resource space, exchange symmetry enforces an exact cancellation between their contributions to the covariance, and hence to the correlation.
\begin{comment}
    This example illustrates a central result of the theory: correlations are not determined by resource overlap alone, but by the relative geometry of deterministic competition and environmental forcing. More generally, resources with a homogeneous environmental noise-to-inflow ratio satisfy
\begin{equation}
    \frac{\omega_{\alpha}^{2}}{\lambda_{\alpha}}
    =
    \text{constant},
\end{equation}
so that $\overline D^{*}$ is proportional to $L$ and the two contributions in Eq.~(\ref{eq:cov2}) cancel for any pair of species. Nonzero correlations therefore require heterogeneity in this ratio, together with preference configurations that prevent cancellation through symmetry. In the two-resource example above, the asymmetry $\omega_1\neq\omega_2$ creates such heterogeneity, while the line $a=b$ remains an exchange-symmetric locus along which the cancellation is restored.
\end{comment}

\subsubsection{Alignment between competitive relaxation and environmental forcing makes correlations predictable by decoupling collective modes}

 In general, the modal representation in
Eq.~(\ref{eq:corr_modes_geometric}) contains contributions from pairs of distinct relaxation modes. A simpler regime arises when environmental fluctuations and deterministic competitive relaxation act along the \emph{same} community modes. In this regime the relative angle between the ecological forces becomes irrelevant, and the  covariance is  controlled by the  modal ratios
between the forcing intensities and relaxation rates. 

For convenience, we consider the abundance-rescaled coordinates, $\delta\mathbf y=(X^*)^{-1/2}\delta\mathbf x$, in which the relaxation and diffusion operators are  both symmetric. Using the symmetrized relaxation matrix already introduced in Eq.~(\ref{eq:A_symmetrized}),
and defining the rescaled diffusion matrix
\begin{equation}
    \widetilde{D}^*
    =
    (X^{*})^{-1/2}D^{*}(X^{*})^{-1/2}
    =
    (X^{*})^{1/2}\overline D^{*}(X^{*})^{1/2},
\end{equation}
the Lyapunov equation~(\ref{eq:lyapunov}) becomes 
\begin{equation}
\label{eq:rescaled_lyapunov}
    \widetilde{\mathcal A}^*\widetilde\Sigma
    +
    \widetilde\Sigma\widetilde{\mathcal A}^*
    =
    \widetilde D^*,
    \qquad
    \widetilde\Sigma
    =
    (X^{\ast})^{-1/2}
    \Sigma
    (X^{\ast})^{-1/2}.
\end{equation}
Here, $\widetilde{\mathcal A}^*$ is symmetric positive definite at a
stable, nondegenerate coexistence state, whereas $\widetilde D^*$ is
symmetric positive semidefinite. 

 Deterministic competitive relaxation and environmental forcing are \emph{aligned} when these two operators commute,
\begin{eqnarray}\label{eq:commutation}
    [\widetilde{\mathcal{A}}^*,\widetilde{D}^*]=0 
\end{eqnarray}
so that they share an orthonormal eigenbasis $\{\mathbf{v}_k\}$, with  
\begin{equation}
\widetilde{\mathcal A}^{\ast}\mathbf v_k
=
\theta_k\mathbf v_k,
\qquad
\widetilde D^{\ast}\mathbf v_k
=
\Delta_k\mathbf v_k.
\end{equation}
We choose the corresponding right and left eigenvectors in abundance
coordinates, introduced in Eq.~(\ref{eq:left-right-eigenvectors}), as
\begin{equation}
\mathbf u_k=(X^\ast)^{1/2}\mathbf v_k,
\qquad
\mathbf w_k=(X^\ast)^{-1/2}\mathbf v_k.
\end{equation}
This choice ensures $\mathbf w_k^T\mathbf u_m=\delta_{km}$.
Using the definition of the modal environmental-forcing vectors in
Eq.~(\ref{eq:collective_env}), their overlaps satisfy
\begin{align}
\mathbf f_k\cdot\mathbf f_m
&=
\mathbf w_k^T D^\ast\mathbf w_m
\nonumber\\
&=
\mathbf v_k^T\widetilde D^\ast\mathbf v_m
=
\Delta_k\delta_{km}.
\end{align}
Thus, environmental forcing does not couple distinct relaxation modes. 
 The stationary covariance is then diagonal in this basis,
\begin{eqnarray}\label{eq:aligned_sigma}
    \widetilde\Sigma
    =
    \sum_k
    \frac{\Delta_k}{2\theta_k}\,
    \mathbf{v}_k\mathbf{v}_k^{T}.
\end{eqnarray}
%Equivalently, because $\widetilde{\mathcal{A}}^*$ and $\widetilde{D}^*$ are diagonal in the same basis, the symmetrized covariance satisfies
\begin{equation}
\label{eq:aligned_sigma_matrix}
    \widetilde\Sigma
    =
    \frac{1}{2}
    (\widetilde{\mathcal{A}}^{*})^{-1}
    \widetilde{D}^*.
\end{equation}
Transforming back to abundance coordinates gives
\begin{equation}
\label{eq:aligned_sigma_abundance}
    \Sigma
    =
    \frac{1}{2}
    (\mathcal{A}^*)^{-1}D^{*}.
\end{equation}
\begin{comment}
    Equation~(\ref{eq:aligned_sigma_abundance}) admits an instructive
reformulation. Because competition and environmental forcing are
described by two distinct geometries, the natural way to compare them
is to measure one in the metric set by the other.
 Weighting the deterministic growth vector by the inverse environmental covariance matrix gives the generalized growth rate:
\begin{equation}
\label{eq:generalized-growth}
G_i(\mathbf{x})
=
\sum_{j}
\overline{D}^{-1}_{ij}(\mathbf{x})
\Lambda_j(\mathbf{x}) .
\end{equation}
 The quantity $G_i(\mathbf{x})$ should be read as a deterministic growth measured in units of the environmental covariance: directions that are strongly forced by environmental fluctuations are down-weighted, whereas directions that are weakly forced are amplified. By taking its derivative and evaluating at the fixed point we obtained the sensitivity matrix
\begin{equation}
\label{eq:sensitivity}
    W_{ij}^{*}
    \equiv
    -
    \left.
    \frac{\partial G_i}{\partial x_j}
    \right|_{\mathbf{x}^{*}}= \gamma
    \sum_k
    \overline D^{*}^{-1}_{ik}L_{kj},
\end{equation}
expressing how the fluctuation of a species j affects the gen.growth rate of i.
Since $\mathcal{A}=\gamma X^{*}L=X^{*}\overline D^{*}W^{*}$,
Eq.~(\ref{eq:aligned_sigma_abundance}) becomes
\begin{equation}
\label{eq:aligned_sigma_W}
    \Sigma
    =
    \frac{1}{2}
    (W^{*})^{-1}X^{*} .
\end{equation}
\end{comment}
In the aligned case, therefore, the stationary covariance is
obtained by filtering environmental forcing through the inverse
relaxation operator: the 
larger the competitive relaxation rate of a collective mode relative to its
forcing intensity, the more rapidly fluctuations along that direction are suppressed. Equivalently, for a fixed common eigenbasis,
the covariance structure is governed by the
modal ratios $\Delta_k/\theta_k$; because there is no cross-mode mixing, the misalignment between their modal bases no longer contributes.

Alignment alone does not imply vanishing correlations, because
different modes may have different values of $\Delta_k/\theta_k$ and their common eigenvectors need not coincide with the individual-species directions. A sufficient condition for all pairwise correlations to vanish is that
 every modal ratio coincides,
$\Delta_k/\theta_k=\mathrm{const}$, 
which is equivalent to
$\widetilde{D}^*\propto\widetilde{\mathcal{A}}^*$, 
or, equivalently,
$\overline D^{*}\propto L^*$.
A general sufficient resource-level condition for this
proportionality is a homogeneous noise-to-inflow ratio,
\begin{eqnarray}
\label{eq:symm_resp}
    \frac{\omega_{\alpha}^2}{\lambda_{\alpha}}
    =
    \kappa
    =
    \mathrm{const}
    \;\Longrightarrow\;
    \mathbf{d}_i^{*}
    =
    \sqrt{\kappa}\,\boldsymbol{\ell}_i^*,
\end{eqnarray}
where we use the shorthand $\mathbf{d}_i^{*}\equiv\mathbf{d}_i(\mathbf{x}^{*})$ and $\boldsymbol{\ell}_i^{*}\equiv\boldsymbol{\ell}_i(\mathbf{x}^{*})$.
As shown in Appendix~\ref{app:fp-diffusion}, this stronger condition
ensures detailed balance of the linearized effective dynamics.
In this case $\overline D^{*}=\kappa L^*$, so that

\begin{equation}
\label{eq:zero_corr_db}
    \widetilde{D}^*
    =
    \frac{\kappa}{\gamma}
    \widetilde{\mathcal{A}}^*,
    \qquad
    \Delta_k
    =
    \frac{\kappa}{\gamma}
    \theta_k,
    \qquad
    \Sigma
    =
    \frac{\kappa}{2\gamma}
    X^{*}.
\end{equation}
Thus, 
all pairwise correlations vanish, ($\Sigma_{ij}=0$ for $i\neq j$) as also found
in GLV models~\cite{camacho2024nonequilibrium}.
Under this homogeneous noise-to-inflow condition, the two vector
families are parallel, with
$\mathbf d_i^{*}=\sqrt{\kappa}\,\boldsymbol\ell_i^*$,
and coincide for $\kappa=1$, corresponding to
$\omega_\alpha^2=\lambda_\alpha$.

To illustrate this aligned regime, we consider the two-species,
three-resource system introduced in Fig.~\ref{fig:1}D and shown in Fig.~\ref{fig:3}C. We parameterize the
exchange-symmetric resource preferences of species 1 and 2 as
\begin{equation}
    \mathbf r_1=(p,1-p,0),
    \qquad
    \mathbf r_2=(0,1-p,p).
\end{equation}
Resources 1 and 3 are species-specific and have identical parameters,
\begin{equation}
    \lambda_1=\lambda_3=\lambda_{\rm prv},
    \qquad
    \omega_1=\omega_3=\omega_{\rm prv},
\end{equation}
whereas resource 2 is shared, with parameters
$\lambda_{\rm sh}$ and $\omega_{\rm sh}$. All other parameters are set to unity. The exchange symmetry implies
$x_1^\ast=x_2^\ast$, $L_{11}^{\ast}=L_{22}^{\ast}$, and
$\overline D_{11}^{\ast}=\overline D_{22}^{\ast}$. Consequently,
$\widetilde{\mathcal A}^*$ and $\widetilde D^*$ share
eigenvectors proportional to $(1,1)$ and $(1,-1)$, corresponding to
coordinated and differential modes, respectively, and are therefore
aligned.
We write
\begin{equation}
    h_\alpha^{\ast}
    \equiv
    h_\alpha(\mathbf x^{\ast})
    =
    \mu_\alpha
    +
    \gamma\sum_k r_k^\alpha x_k^{\ast},
\end{equation}
and define
$h_{\rm prv}^{\ast}\equiv h_1^{\ast}=h_3^{\ast}$ and $h^*_\mathrm{sh}\equiv h_2^*$.
The common private- and shared-resource components of the
depletion-weighted preference vectors are
\begin{equation}
    \ell_{\rm prv}^{\ast}
    \equiv
    \frac{p\sqrt{\lambda_{\rm prv}}}
    {h_{\rm prv}^{\ast}},
    \qquad
    \ell_{\rm sh}^{\ast}
    \equiv
    \frac{(1-p)\sqrt{\lambda_{\rm sh}}}
    {h_{\rm sh}^{\ast}}.
\end{equation}
Thus,
\begin{equation}
    \boldsymbol\ell_1^{\ast}
    =
    (\ell_{\rm prv}^{\ast},\ell_{\rm sh}^{\ast},0),
    \qquad
    \boldsymbol\ell_2^{\ast}
    =
    (0,\ell_{\rm sh}^{\ast},\ell_{\rm prv}^{\ast}),
\end{equation}
and the competitive-overlap entries are
\begin{equation}
    L_{11}^{\ast}
    =
    L_{22}^{\ast}
    =
    (\ell_{\rm prv}^{\ast})^2
    +
    (\ell_{\rm sh}^{\ast})^2,
    \qquad
    L_{12}^{\ast}
    =
    (\ell_{\rm sh}^{\ast})^2.
\end{equation}

To make the environmental balance explicit, we define
\begin{equation}
    q_{\rm prv}
    \equiv
    \frac{\omega_{\rm prv}^{2}}{\lambda_{\rm prv}},
    \qquad
    q_{\rm sh}
    \equiv
    \frac{\omega_{\rm sh}^{2}}{\lambda_{\rm sh}}.
\end{equation}
The environmental-response overlaps are then
\begin{eqnarray}
    &\overline D_{11}^{\ast}&
    =
    \overline D_{22}^{\ast}
    =
    q_{\rm prv}(\ell_{\rm prv}^{\ast})^2
    +
    q_{\rm sh}(\ell_{\rm sh}^{\ast})^2,
    \nonumber\\
    &\overline D_{12}^{\ast}&
    =
    q_{\rm sh}(\ell_{\rm sh}^{\ast})^2
    =
    q_{\rm sh}L_{12}^{\ast}.
\end{eqnarray}

Substituting this relation into the two-species result in
Eq.~(\ref{eq:cov2}) gives
\begin{equation}
\label{eq:cov_2x3_an1}
    \Sigma_{12}
    =
    K L_{12}^{\ast}
    \left[
        q_{\rm sh}
        -
        \frac{1}{2}
        \left(
            \frac{\overline D_{11}^{\ast}}{L_{11}^{\ast}}
            +
            \frac{\overline D_{22}^{\ast}}{L_{22}^{\ast}}
        \right)
    \right].
\end{equation}
Moreover,
\begin{equation}
    \frac{\overline D_{11}^{\ast}}{L_{11}^{\ast}}
    =
    \frac{\overline D_{22}^{\ast}}{L_{22}^{\ast}}
    =
    \frac{
        q_{\rm prv}(\ell_{\rm prv}^{\ast})^2
        +
        q_{\rm sh}(\ell_{\rm sh}^{\ast})^2
    }{
        (\ell_{\rm prv}^{\ast})^2
        +
        (\ell_{\rm sh}^{\ast})^2
    },
\end{equation}
which is a convex combination of $q_{\rm prv}$ and $q_{\rm sh}$.
Therefore,
\begin{align}
    \Sigma_{12}
    &=
    K L_{12}^{\ast}
    \frac{(\ell_{\rm prv}^{\ast})^2}
    {
        (\ell_{\rm prv}^{\ast})^2
        +
        (\ell_{\rm sh}^{\ast})^2
    }
    (q_{\rm sh}-q_{\rm prv})
    \nonumber\\
    &\equiv
    \widehat K L_{12}^{\ast}
    \left(
        \frac{\omega_{\rm sh}^{2}}{\lambda_{\rm sh}}
        -
        \frac{\omega_{\rm prv}^{2}}{\lambda_{\rm prv}}
    \right),
\label{eq:aligned_private_shared_covariance}
\end{align}
where
\begin{equation}
    \widehat K
    \equiv
    K
    \frac{(\ell_{\rm prv}^{\ast})^2}
    {
        (\ell_{\rm prv}^{\ast})^2
        +
        (\ell_{\rm sh}^{\ast})^2
    }
    >0
\end{equation}
for $0<p<1$ within the nondegenerate coexistence region.
Consequently, 
\begin{equation}
\label{eq:aligned_private_shared_sign}
    \operatorname{sign}(\Sigma_{12})
    =
    \operatorname{sign}
    \left(
        \frac{\omega_{\rm sh}^{2}}{\lambda_{\rm sh}}
        -
        \frac{\omega_{\rm prv}^{2}}{\lambda_{\rm prv}}
    \right).
\end{equation}

Equation~(\ref{eq:aligned_private_shared_sign}) predicts the
correlation regimes shown in  Fig.~\ref{fig:3}C.
When $q_{\rm sh}<q_{\rm prv}$, fluctuations associated with the private
resources dominate relative to their inflows, and resource-mediated
relaxation produces a negative covariance. Increasing
$\omega_{\rm sh}$ raises $q_{\rm sh}$ and strengthens the coordinated
environmental forcing of the two species, eventually producing a
positive covariance. Conversely, increasing $\lambda_{\rm sh}$ at
fixed $\omega_{\rm sh}$ decreases $q_{\rm sh}$; a larger noise amplitude
is therefore required to reach the positive-correlation regime. The
zero-correlation boundary is
\begin{equation}
\label{eq:private_shared_zero_boundary}
    \frac{\omega_{\rm sh}^{2}}{\lambda_{\rm sh}}
    =
    \frac{\omega_{\rm prv}^{2}}{\lambda_{\rm prv}},
\end{equation}
which is precisely the homogeneous noise-to-inflow condition in
Eq.~(\ref{eq:symm_resp}). At this boundary,
$\mathbf d_i^{\ast}=\sqrt{\kappa}\,
\boldsymbol{\ell}_i^{\ast}$ for both species and the coordinated and
differential modal contributions cancel exactly. Because Eq.~(\ref{eq:private_shared_zero_boundary}) involves only noise-to-inflow ratios, the boundary $\omega_{\rm sh}^{*}=\omega_{\rm prv}\sqrt{\lambda_{\rm sh}/\lambda_{\rm prv}}$ should shift with the private inflow but be insensitive to the species loss rate $\delta$, to the removal rate $\mu_{\rm sh}$ of the shared resource and to the uptake strength $\gamma$. Both predictions are borne out by simulations: the boundary follows this curve at $\lambda_{\rm prv}=1$, $3$ and $20$ (Fig.~S2 of the SM, summarized as a phase diagram in Fig.~S4), and it stays pinned at $\omega_{\rm sh}=\omega_{\rm prv}$ (for $\lambda_{\rm prv}=\lambda_{\rm sh}$) when $\delta$, $\mu_{\rm sh}$ or $\gamma$ are varied (Fig.~S3). In Fig.~\ref{fig:3}D, we vary $p$
and therefore the distance between the exchange-symmetric preference
vectors while setting
$\lambda_{\rm sh}=\lambda_{\rm prv}=\lambda$. In this case,
Eq.~(\ref{eq:aligned_private_shared_covariance}) reduces to

\begin{equation}
\label{eq:cov_2x3_an2}
    \Sigma_{12}
    =
    \widehat K L_{12}^{\ast}
    \frac{
        \omega_{\rm sh}^{2}-\omega_{\rm prv}^{2}
    }{\lambda},
    \qquad
    \widehat K>0.
\end{equation}
Within this one-parameter family, we measure the dissimilarity of the two bare preference vectors by their normalized angular distance,
\begin{equation}
\label{eq:preference_distance_symmetric}
    d_r
    \equiv
    \frac{2}{\pi}\arccos\!\left(
    \frac{\mathbf r_1\cdot\mathbf r_2}
         {\lVert\mathbf r_1\rVert\,\lVert\mathbf r_2\rVert}\right)
    =
    \frac{2}{\pi}\arccos\!\left[
    \frac{(1-p)^2}{p^2+(1-p)^2}\right],
\end{equation}
which grows monotonically with $p$ from $d_r=0$ for identical preferences ($p=0$) to $d_r=1$ for orthogonal ones ($p=1$), and is the preference distance plotted in Fig.~\ref{fig:3}D,
whereas their bare overlap is
$\mathbf r_1\cdot\mathbf r_2=(1-p)^2$. Thus, preference distance enters the
covariance through the overlap-dependent prefactor
$\widehat K L_{12}^{\ast}$, while the contrast
$\omega_{\rm sh}^{2}-\omega_{\rm prv}^{2}$ multiplies this prefactor and
determines its sign. At the maximum preference distance,
$d_r=1$, corresponding to $p=1$, each species consumes only its
own private resource, giving trivially
$
    \Sigma_{12}=0
$
independently of the fluctuation amplitudes.  For nonzero shared-resource overlap, the correlation
is negative when $\omega_{\rm sh}<\omega_{\rm prv}$, vanishes when
$\omega_{\rm sh}=\omega_{\rm prv}$, and is positive when
$\omega_{\rm sh}>\omega_{\rm prv}$, consistently with the simulations
and theoretical predictions in Fig.~\ref{fig:3}D. The same organization persists at other competition strengths: raising the private inflow $\lambda_{\rm prv}$ at fixed $\lambda_{\rm sh}$ lowers the threshold amplitude and shifts the whole family of curves toward positive correlations, whereas lowering it has the opposite effect (Fig.~S1 of the SM).
\subsubsection{Resource-guild structure can effectively align competitive relaxation and environmental forcing}

When moving beyond two species, the strict alignment described above becomes exceptional, obscuring the interpretation of correlations. 
As shown in Appendix~\ref{app:fp-diffusion}, writing
$q_\alpha\equiv\omega_\alpha^2/\lambda_\alpha$, a sufficient
resource-level condition for
$[\widetilde{\mathcal A}^*,\widetilde D^*]=0$ is
\begin{equation}
\label{eq:resource_alignment_condition}
    \left(
        \frac{\omega_\alpha^2}{\lambda_\alpha}
        -
        \frac{\omega_\beta^2}{\lambda_\beta}
    \right)
    \sum_{i=1}^{N}
    x_i^\ast r_i^\alpha r_i^\beta
    =
    0
    \qquad
    \text{for every pair }(\alpha,\beta).
\end{equation}
When the resource-use vectors
\begin{equation}
    \mathbf v^\alpha
    =
    \frac{1}{h_\alpha^\ast}
    \begin{pmatrix}
        r_1^\alpha & \cdots & r_N^\alpha
    \end{pmatrix}^{T}
\end{equation}
are linearly independent,
Eq.~(\ref{eq:resource_alignment_condition}) is also necessary and is
therefore equivalent to modal alignment. %When these vectors are
%linearly dependent, the condition remains sufficient but need not be necessary, because nonzero contributions from different resource pairs
%can cancel after projection into species space.

At an interior coexistence state, abundances and resource
preferences are non-negative. Therefore,
$\sum_i x_i^\ast r_i^\alpha r_i^\beta=0$ if and only if no species
co-utilizes resources $\alpha$ and $\beta$. Under
Eq.~(\ref{eq:resource_alignment_condition}), co-utilized resources must
therefore have the same noise-to-inflow ratio. Heterogeneous ratios can
occur without breaking this pairwise alignment condition only across
disconnected resource-use modules, that is, groups of resources that
are not jointly consumed by any species. 
In addition, when many species interact, the correlation between any pair of species is affected not only by their direct coupling but also by indirect paths mediated through the rest of the community \cite{zelnik2024collectively}. These indirect contributions can obscure the ecological origin of a pairwise correlation.

Nevertheless, the private/shared-resource example suggests that the
sign of correlations can remain interpretable even when many species interact. Private-resource fluctuations directly perturb individual
species, whereas shared-resource fluctuations perturb several species
together. Both types of perturbations affect directly or indirectly (thanks to competition) all the species in the community. We therefore ask whether the balance between
shared environmental forcing and resource-mediated competition
continues to predict the predominant correlation sign in larger
communities with the same resource organization.

\begin{figure}
\centering
	\includegraphics{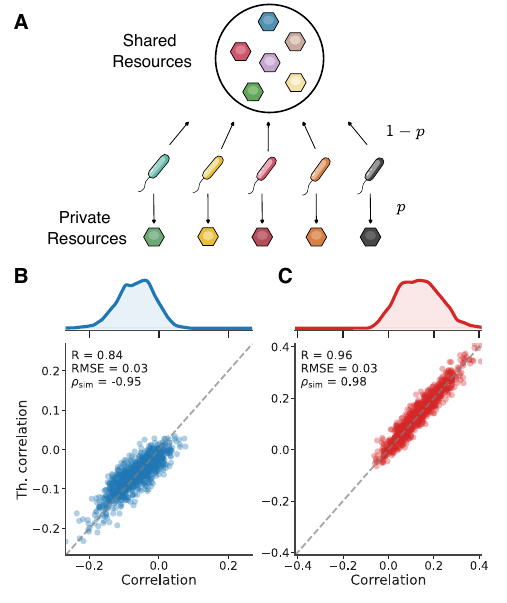}
    \caption{\textbf{Environmental noise shifts the sign of species correlations.}
    \textbf{(A)} Schematic of the model. Each species consumes a species-specific private resource with weight $p$ and competes for a small pool of shared resources, with preferences over the shared pool drawn randomly and normalized to total weight $1-p$.
    \textbf{(B)} Theoretical versus simulated species–species correlations when noise on shared resources is weak, $\omega_{\mathrm{sh}}=0.2$, compared to private noise, $\omega_{\mathrm{prv}}=0.5$. In this regime, correlations are predominantly negative, reflecting competition mediated by the shared resource pool.
    \textbf{(C)} Same as (B), but with strong noise on shared resources, $\omega_{\mathrm{sh}}=2.0$. 
    Enhanced shared environmental forcing shifts correlations toward positive values.
    Each point is a species pair, pooled over $20$ preference realizations (the same in both panels, see SM for further details); theoretical values follow Eq.~(\ref{eq:pearson_th}), and the top curve is the distribution of simulated values. $R$ and RMSE: Pearson coefficient and root-mean-square deviation between theory and simulation; $\rho_{\rm sim}=\sum\rho_{ij}/\sum|\rho_{ij}|$: magnitude-weighted sign balance of the simulated correlations. Parameters: species number $N=10$, resource number $S=15$ ($K_{\rm sh}=5$ shared), preference weight $p=0.5$, resource inflow rates $\lambda_{\mathrm{sh}}=10$, $\lambda_{\mathrm{prv}}=3$. All other parameters are set to unity.}

\label{fig:4}
\end{figure}

To explore this mechanism, we generalize the private/shared resource setting to many species by assuming that each species consumes a species-specific private resource with weight $p$ and competes for a small pool of shared resources, with preferences over the shared pool drawn randomly and normalized to total weight $1-p$ (see Fig.~\ref{fig:4}A for illustration).

All private resources are assigned the same noise-to-inflow ratio,
as are all shared resources:
\begin{equation}
    q_{\rm prv}
    =
    \frac{\omega_{\rm prv}^2}{\lambda_{\rm prv}},
    \qquad
    q_{\rm sh}
    =
    \frac{\omega_{\rm sh}^2}{\lambda_{\rm sh}}.
\end{equation}
Let $L^*_{\rm prv}$ and $L^*_{\rm sh}$ denote the private- and
shared-resource contributions to the competitive-overlap matrix. Since
the environmental-response contribution of each resource differs from
its competitive contribution by its noise-to-inflow ratio, we have
\begin{equation}
\label{eq:private_shared_geometry}
    L^*
    =
    L_{\rm prv}^*+L_{\rm sh}^*,
    \qquad
    \overline D^\ast
    =
    q_{\rm prv}L_{\rm prv}^*
    +
    q_{\rm sh}L_{\rm sh}^*.
\end{equation}
Defining
\begin{equation}
    \widetilde L_{\rm prv}^*
    =
    (X^\ast)^{1/2}L_{\rm prv}^*(X^\ast)^{1/2},
    \qquad
    \widetilde L_{\rm sh}^*
    =
    (X^\ast)^{1/2}L_{\rm sh}^*(X^\ast)^{1/2},
\end{equation}
the rescaled relaxation and diffusion operators become
\begin{equation}
\label{eq:private_shared_operators}
    \widetilde{\mathcal A}^*
    =
    \gamma
    \left(
        \widetilde L_{\rm prv}^*
        +
        \widetilde L_{\rm sh}^*
    \right),
    \qquad
    \widetilde D^*
    =
    q_{\rm prv}\widetilde L_{\rm prv}^*
    +
    q_{\rm sh}\widetilde L_{\rm sh}^*.
\end{equation}
Their commutator is therefore
\begin{equation}
\label{eq:private_shared_commutator}
    [\widetilde{\mathcal A}^*,\widetilde D^*]
    =
    \gamma
    \left(q_{\rm sh}-q_{\rm prv}\right)
    [\widetilde L_{\rm prv}^*,\widetilde L_{\rm sh}^*].
\end{equation}

Equation~(\ref{eq:private_shared_commutator}) identifies two routes
to exact alignment. First, if $q_{\rm sh}=q_{\rm prv}$, then
$\widetilde D^*\propto\widetilde{\mathcal A}^*$ and all pairwise
correlations vanish. Second, the operators remain aligned for
$q_{\rm sh}\neq q_{\rm prv}$ whenever the private and shared
contributions commute. This second mechanism occurs exactly in the
exchange-symmetric two-species example, where the private-resource
contribution is proportional to the identity.

In the larger community, $\widetilde L_{\rm prv}^{*}$ is exactly
diagonal because each private resource is consumed by only one
species. Writing $g_i^*=x_i^{*}(L_{\rm prv}^*)_{ii}$ gives
\begin{equation}
\widetilde L_{\rm prv}^*
=\operatorname{diag}(g^*_1,\ldots,g^*_N),
\end{equation}
and hence
\begin{equation}
[\widetilde L_{\rm prv}^{*},\widetilde L_{\rm sh}^{*}]_{ij}
=(g^*_i-g^*_j)(\widetilde L_{\rm sh}^{*})_{ij}.
\end{equation}
If all $g^*_i$ are equal, the private contribution is proportional to
the identity and the two operators are exactly aligned, even when
$q_{\rm sh}\neq q_{\rm prv}$. Differences between the $g^*_i$ generate
departures from this commutation condition, with similar values
reducing the corresponding commutator entries. Moreover, a pool of
$K_{\rm sh}$ shared resources gives a shared contribution of rank
at most $K_{\rm sh}$. The decomposition thus separates
species-specific self-regulation from a limited number of shared
resource directions through which competition and common
environmental forcing act.

For the guild-structured communities considered here, the two-species
criterion correctly anticipates the predominant sign of pairwise
correlations. With the inflow rates used in Fig.~\ref{fig:4}, weak
shared-resource noise ($\omega_{\rm sh}=0.2$) gives
$q_{\rm sh}<q_{\rm prv}$ and predominantly negative correlations,
whereas stronger shared-resource noise ($\omega_{\rm sh}=2.0$)
gives $q_{\rm sh}>q_{\rm prv}$ and predominantly positive
correlations. Shared-resource fluctuations directly drive species
together, while fluctuations in private resources can generate
negative correlations through resource competition. Thus, the
balance identified in the two-species system remains a useful guide
to correlation signs in these larger communities. The theoretical correlations in Fig.~\ref{fig:4} are the Pearson coefficients of Eq.~(\ref{eq:pearson_th}), computed from
the full community Lyapunov equation, Eq.~(\ref{eq:lyapunov}),
which also includes indirect effects mediated by the other species; they agree quantitatively with the simulated correlations. %with Pearson coefficients $R=0.84$ and $0.96$ between predicted and measured values and a root-mean-square deviation of $0.03$ in both regimes.

\section{Conclusions and discussion}
In this work, we developed a theoretical framework to determine how the balance between resource competition and environmental fluctuations shapes abundance correlations in microbial
communities. Our analysis has revealed that the geometry of growth response vectors in resource preference space determines the balance between these ecological forces. In particular, correlations are not determined only by the overlap of species preference vectors, but by the geometric balance of competition and environmental filtering. Furthermore, when competitive relaxation and environmental forcing are aligned, a simpler and more interpretable picture emerges: collective modes decouple, and 
each modal variance is determined by its forcing intensity
divided by twice its relaxation rate.

Importantly, our analysis shows that even in systems governed by purely competitive interactions, the sign of species--species correlations can switch from negative to positive depending on  mean resource inflows, fluctuation amplitudes, and resource preferences.  Consequently, correlations are not direct proxies for ecological interactions: they are emergent observables shaped  jointly by competitive relaxation and environmental forcing. This result highlights a key consideration for network inference methods based on co-abundance data, in which positive associations are sometimes interpreted as evidence of facilitative interactions. Our results suggest that such correlations can instead emerge from shared environmental responses, underscoring the need for caution when inferring ecological interactions from statistical associations \cite{Faust2012, Sireci-PNAS,CamachoPNAS, Kroeker, chen2025inferring, lopez}. However, let us note that our predictions concern temporal covariances and correlations of
absolute abundances within a stationary community. Applying them
to relative-abundance or cross-sectional data requires accounting
for compositional normalization and for variation among communities,
respectively. In any case, our framework provides a theoretical tool to systematically decompose the contributions of microbial interactions and environmental variability.

From a theoretical standpoint, our results emphasize that ecological dynamics cannot, in general, be reduced \emph{a priori} to traditional generalized Lotka--Volterra descriptions when environmental variability is explicitly propagated through resource dynamics. The effective species-level model derived here shows that the competitive-overlap matrix $L$ and the environmental-response overlap matrix $\overline{D}$ describe distinct resource-induced geometries, and the resulting correlations depend on their relation
rather than on the competitive interaction structure alone.

The present results also have a clear domain of validity. The effective description assumes that resources relax faster than species abundances and that environmental fluctuations remain sufficiently moderate for the time-scale separation to be accurate. The correlation theory additionally relies on linearization around a stable coexistence state. 

Strong fluctuations, extinction events, transitions between multiple attractors, and temporally structured environmental perturbations may therefore produce behavior beyond the present approximation. Extending the framework to correlated or colored resource fluctuations would provide a natural test of how the environmental-forcing geometry changes beyond independent white-noise inputs.
Furthermore, ecological systems may instead exhibit periodic or chaotic attractors, where covariances remain well defined but reflect trajectory-dependent amplification and relaxation rather than fluctuations around a single state. A natural extension of our modal framework would replace the fixed relaxation modes by Floquet modes for periodic attractors or covariant Lyapunov vectors for chaotic dynamics, allowing environmental forcing to be resolved along dynamically stable and unstable directions.

Many promising directions remain open for future work. Microbial growth is often co-limited by multiple biotic and abiotic factors \cite{held2024nutrient, Ratzke, temperature}, leading to differences between consumption and growth \cite{blumenthal2024phase, goldberg2026A}. Furthermore, microbes can modify their environment through resource overflow, either cross-feeding other species or producing toxic byproducts \cite{dal2021resource, lopez, piccardi2019toxicity}. All these effects strongly influence the coexistence of species, making it a collective property not predictable from pairwise interactions \cite{chang2023emergent,aguade2026emergent}.  We expect all these processes to strongly influence collective community responses to environmental fluctuations, and extensions of our framework could provide a unified basis to study them.

Although the modal formulation applies to any number of species and resources, most of our exact results and numerical tests concern small communities. The resource-guild example suggests how to go further by extending our analysis to multiple guilds \cite{crocker2025timescale}. Many microbial communities are organized into functional groups, such as fermenters and respirators, whose members compete strongly for the same resources and interact more weakly, or only indirectly, with other groups. In our framework, this organization would appear as a block structure in both the competitive and the environmental-response geometries. The sign and strength of correlations would then depend mainly on which resources are shared within and between guilds, and on how strongly each of them fluctuates. This opens the possibility of a coarse-grained description, in which the response of a diverse community is captured by a small number of guild-level modes.

To understand large and structured communities a deeper mathematical characterization of the correlation structure is needed. A combination of the present framework with techniques from disordered systems, such as dynamical mean-field theory, would be particularly appropriate, especially for building a bridge with empirical macroecological patterns \cite{calvo2026microbiomeassociationdiversityreflects} and principal component analysis of ecological communities \cite{peris2026least}. 

In summary, our framework offers a theoretical lens for understanding how environmental fluctuations excite collective modes and how their variances emerge from the balance between environmental forcing and competition.

\section*{Appendices}
\appendix

Throughout the appendices, a superscript $\ast$ denotes evaluation at
the deterministic interior coexistence state. State-dependent quantities retain
their argument $\mathbf x$ and are not starred. A tilde denotes the
abundance rescaling used in the main text; $\Sigma$ and
$\widetilde\Sigma$ denote stationary covariances and remain unstarred.

\section{Derivation and validity of the effective model via timescale separation}
\label{app:eff}
\subsection{Linearized species and resource dynamics}
\label{app:timescales}
Let $(\mathbf x^\ast,\mathbf R^\ast)$ be a stable, nondegenerate
interior equilibrium of the deterministic part of
Eqs.~(\ref{eq:SCR1})--(\ref{eq:SCR2}). It satisfies
\begin{equation}
    \sum_\alpha r_i^\alpha R_\alpha^\ast=\delta_i,
    \qquad
    R_\alpha^\ast=\frac{\lambda_\alpha}{h_\alpha^\ast},
    \qquad h_\alpha^\ast=h_\alpha(\mathbf x^\ast).
\end{equation}
Write $x_i=x_i^\ast+\delta x_i$ and
$R_\alpha=R_\alpha^\ast+\delta R_\alpha$. To first order, the
species equation contains the terms
\begin{equation}
    \frac{d\delta x_i}{dt}
    =\underbrace{\left(\sum_\alpha r_i^\alpha R_\alpha^\ast
                 -\delta_i\right)}_{=\,0}\delta x_i
      +x_i^\ast\sum_\alpha r_i^\alpha\delta R_\alpha.
\end{equation}
The coefficient of $\delta x_i$ vanishes because the deterministic
per-capita growth of a coexisting species is zero. Linearizing the
resource equation as well therefore gives
\begin{align}
    \frac{d\delta x_i}{dt}
    &=x_i^\ast\sum_\alpha r_i^\alpha\delta R_\alpha,
    \label{eq:lin-x}\\
    d\delta R_\alpha
    &=\left[-h_\alpha^\ast\delta R_\alpha
       -\gamma R_\alpha^\ast\sum_jr_j^\alpha\delta x_j\right]dt
       +\omega_\alpha dW_\alpha.
    \label{eq:lin-R}
\end{align}
Here the $W_\alpha$ are independent standard Wiener processes.
Equation~(\ref{eq:lin-x}) has no direct abundance-restoring term;
the feedback acts through the resource changes in
Eq.~(\ref{eq:lin-R}).

The exact solution of the linearized resource equation is
\begin{align}
    \delta R_\alpha(t)
    &=e^{-h_\alpha^\ast t}\delta R_\alpha(0)
    \nonumber\\
    &\quad-\gamma R_\alpha^\ast\sum_j r_j^\alpha
      \int_0^t e^{-h_\alpha^\ast(t-s)}\delta x_j(s)\,ds
    \nonumber\\
    &\quad+\omega_\alpha
      \int_0^t e^{-h_\alpha^\ast(t-s)}\,dW_\alpha(s).
    \label{eq:lin-R-solution}
\end{align}
The exponential factor means that a perturbation's contribution
decays over the resource relaxation time $1/h_\alpha^\ast$.
If abundances change little during this time, we can replace
$\delta x_j(s)$ by $\delta x_j(t)$ in the first integral. After
the initial resource transient,
\begin{align}
    \int_0^t e^{-h_\alpha^\ast(t-s)}\delta x_j(s)\,ds
    &\simeq\delta x_j(t)\frac{1-e^{-h_\alpha^\ast t}}
                                  {h_\alpha^\ast}
    \nonumber\\
    &\simeq\frac{\delta x_j(t)}{h_\alpha^\ast}.
    \label{eq:app-slow-integral}
\end{align}
This is the step that converts resource depletion into the
instantaneous competitive term of the effective model.

The stochastic integral in Eq.~(\ref{eq:lin-R-solution}) is a
weighted sum of independent Wiener increments. Its mean is zero
and its variance is
\begin{align}
    \operatorname{Var}\!\left[
      \omega_\alpha\int_0^t e^{-h_\alpha^\ast(t-s)}dW_\alpha(s)
    \right]
    &=\omega_\alpha^2\int_0^t e^{-2h_\alpha^\ast(t-s)}ds
    \nonumber\\
    &=\frac{\omega_\alpha^2}{2h_\alpha^\ast}
       (1-e^{-2h_\alpha^\ast t}).
    \label{eq:app-filtered-noise-variance}
\end{align}
This is the variance of the explicit noise term, not of the full
coupled resource fluctuation. Species respond to the resource
fluctuations accumulated over time. For that accumulated noise,
the order of integration can be exchanged to give
\begin{align}
    &\omega_\alpha\int_0^t ds
      \int_0^s e^{-h_\alpha^\ast(s-u)}dW_\alpha(u)
    \nonumber\\
    &\qquad=\frac{\omega_\alpha}{h_\alpha^\ast}
      [W_\alpha(t)-W_\alpha(0)]
    \nonumber\\
    &\qquad\quad-\frac{\omega_\alpha}{h_\alpha^\ast}
      \int_0^t e^{-h_\alpha^\ast(t-u)}dW_\alpha(u).
    \label{eq:app-integrated-resource-noise}
\end{align}
The variance of the first term grows with $t$, whereas the variance
of the last term remains bounded. On intervals long compared with
$1/h_\alpha^\ast$ but short compared with abundance relaxation,
this gives the effective noise amplitude
$\omega_\alpha/h_\alpha^\ast$. Substitution into the species
equation then gives, to leading order in the separation of timescales,
\begin{equation}
    d\delta\mathbf x=-\mathcal A^\ast\delta\mathbf x\,dt
                     +\mathcal B^\ast d\mathbf W,
    \label{eq:closed-x}
\end{equation}
where
\begin{align}
    \mathcal A_{ij}^\ast
    &=\gamma x_i^\ast\sum_\alpha
      \frac{r_i^\alpha r_j^\alpha\lambda_\alpha}
           {(h_\alpha^\ast)^2}
      =\gamma x_i^\ast L_{ij}^\ast,\\
    \mathcal B_{i\alpha}^\ast
    &=\frac{x_i^\ast r_i^\alpha\omega_\alpha}{h_\alpha^\ast}.
\end{align}
These are the coefficients in
Eqs.~(\ref{eq:relaxation-matrix}) and~(\ref{eq:Bstar}). Their noise
amplitudes are constant, so the It\^o and Stratonovich prescriptions
coincide for this linearized equation.

\subsection{Validity of the timescale separation}
An abundance mode with relaxation rate $\theta_k$ decays as
$e^{-\theta_k t}$, so its relaxation time is $1/\theta_k$.
With abundances held fixed, resource $\alpha$ relaxes in time
$1/h_\alpha^\ast$. We require even the slowest resource to relax
much faster than the fastest abundance mode. This gives
\begin{equation}
    \epsilon
    =\frac{\text{slowest resource relaxation time}}
           {\text{fastest abundance relaxation time}}
    =\frac{\max_k\theta_k}{\min_\alpha h_\alpha^\ast}\ll1.
    \label{eq:epsilon_app}
\end{equation}
Thus resources adjust before abundances change appreciably, which
justifies Eq.~(\ref{eq:app-slow-integral}) and the noise reduction
above. The $h_\alpha^\ast$ are the resource rates with abundances
held fixed; they are not generally eigenvalues of the full coupled
system. This comparison is local to coexistence, so it also requires
fluctuations small enough for the linearization to remain appropriate.

For one species and one resource with $r=1$ and $\lambda>\mu\delta$,
\begin{equation}
    x^\ast=\frac{\lambda-\mu\delta}{\gamma\delta},
    \qquad h^\ast=\frac{\lambda}{\delta},
    \qquad\theta=\frac{\gamma x^\ast\delta^2}{\lambda}.
\end{equation}
Consequently,
\begin{equation}
    \epsilon=\frac{\theta}{h^\ast}
    =\frac{\delta^2(\lambda-\mu\delta)}{\lambda^2}
    \simeq\frac{\delta^2}{\lambda}
    \quad(\lambda\gg\mu\delta).
    \label{eq:app-epsilon-one}
\end{equation}

\section{Fokker--Planck equation, diffusion matrix, and detailed balance}
\label{app:fp-diffusion}
Define the state-dependent abundance drift and noise-amplitude matrix
as
\begin{equation}
    F_i(\mathbf x)=x_i\Lambda_i(\mathbf x),
    \qquad
    \mathcal B_{i\alpha}(\mathbf x)=x_i d_i^\alpha(\mathbf x).
    \label{eq:B-component}
\end{equation}
Thus $\mathcal B^\ast=\mathcal B(\mathbf x^\ast)$ agrees with
Eq.~(\ref{eq:Bstar}). For the Stratonovich equation
$dx_i=F_i\,dt+\sum_\alpha\mathcal B_{i\alpha}\circ dW_\alpha$, the
Fokker--Planck equation is
\begin{align}
    \partial_t P
    &=-\sum_i\partial_i(F_iP)
    \nonumber\\
    &\quad+\frac12\sum_{i,j,\alpha}
    \partial_i\!\left[\mathcal B_{i\alpha}
    \partial_j(\mathcal B_{j\alpha}P)\right],
    \label{eq:fp-stratonovich}
\end{align}
where $\partial_i=\partial/\partial x_i$. The corresponding
abundance-level covariance intensity is
\begin{equation}
    D_{ij}(\mathbf x)
    =\sum_\alpha\mathcal B_{i\alpha}(\mathbf x)
                   \mathcal B_{j\alpha}(\mathbf x)
    =x_ix_j\overline D_{ij}(\mathbf x),
    \label{eq:D-total}
\end{equation}
as in Eqs.~(\ref{eq:Dbar}) and~(\ref{eq:D}). With the unit-intensity
white-noise convention in Eq.~(\ref{eq:WhiteNoiseMain}), the diffusion
term in the Fokker--Planck equation carries the factor $1/2$.

The deterministic per-capita growth is a gradient field:
\begin{align}
    \frac{\partial\Lambda_i}{\partial x_j}
    &=-\gamma L_{ij}(\mathbf x),
    \label{eq:app-symmetric-jacobian}\\
    \boldsymbol\Lambda&=-\nabla\Psi,
    \qquad
    \Psi(\mathbf x)=\sum_i\delta_i x_i
      -\frac1\gamma\sum_\alpha\lambda_\alpha\ln h_\alpha(\mathbf x),
    \label{eq:app-potential}
\end{align}
which follows from Eq.~(\ref{eq:derivative_Lambda}). For positive
inflows, Eqs.~(\ref{eq:d_vector_component}) and~(\ref{eq:l_vector})
also give the resource-wise relation
\begin{equation}
    d_i^\alpha(\mathbf x)
    =\frac{\omega_\alpha}{\sqrt{\lambda_\alpha}}\,
      \ell_i^\alpha(\mathbf x).
    \label{eq:app-dl-ratio}
\end{equation}
Writing this as a product avoids division by a zero preference
component.

\subsection{One-species stationary density}
\label{app:one-species-density}
For one species and one resource with $r=1$, write
\begin{equation}
    F(x)=x\left[\frac{\lambda}{\mu+\gamma x}-\delta\right],
    \qquad \mathcal B(x)=\frac{\omega x}{\mu+\gamma x}.
\end{equation}
For $\omega>0$, the one-dimensional Fokker--Planck equation has
the conservation form
\begin{equation}
    \partial_tP=-\partial_xJ,
    \qquad
    J=F(x)P-\frac12\mathcal B(x)
                  \partial_x[\mathcal B(x)P].
\end{equation}
Stationarity requires $\partial_xJ_{\rm st}=0$, so the current
is constant in $x$. With no probability flux through the boundaries
of $x>0$, that constant is zero. Therefore
\begin{align}
    \frac{d}{dx}[\mathcal B(x)P_{\rm st}(x)]
    &=\frac{2F(x)}{\mathcal B(x)}P_{\rm st}(x),\\
    \frac{d}{dx}\ln[\mathcal B(x)P_{\rm st}(x)]
    &=\frac{2F(x)}{\mathcal B(x)^2}.
\end{align}
Integrating this last equation gives
\begin{equation}
    P_{\rm st}(x)\propto\frac{1}{\mathcal B(x)}
      \exp\left[\int^x\frac{2F(u)}{\mathcal B(u)^2}\,du\right].
    \label{eq:app-density-integral}
\end{equation}
For the present model, the integrand is
\begin{equation}
    \frac{2F(u)}{\mathcal B(u)^2}
    =\frac{2}{\omega^2}\left[
      \frac{\mu(\lambda-\mu\delta)}{u}
      +\gamma(\lambda-2\mu\delta)-\delta\gamma^2u\right].
\end{equation}
Hence
\begin{align}
    \int^x\frac{2F(u)}{\mathcal B(u)^2}\,du
    &=\frac{2\mu(\lambda-\mu\delta)}{\omega^2}\ln x
    \nonumber\\
    &\quad+\frac{2\gamma(\lambda-2\mu\delta)x
                -\delta\gamma^2x^2}{\omega^2}
      +\mathrm{const}.
\end{align}
Using $1/\mathcal B(x)=(\mu+\gamma x)/(\omega x)$ and absorbing
constant factors into the normalization gives
\begin{equation}
    {P_{\rm st}(x)=\frac{1}{Z}(\mu+\gamma x)x^{\nu-1}
    \exp\!\left[-\frac{\gamma x}{\omega^2}
      (\gamma\delta x-2\lambda+4\mu\delta)\right]},
    \label{eq:app-one-species-density}
\end{equation}
where $x>0$ and $\nu=2\mu(\lambda-\mu\delta)/\omega^2$.
This is Eq.~(\ref{eq:pa1st}) of the main text. Its normalization is
\begin{equation}
    Z=\int_0^\infty(\mu+\gamma x)x^{\nu-1}
    \exp\!\left[-\frac{\gamma x}{\omega^2}
      (\gamma\delta x-2\lambda+4\mu\delta)\right]dx.
\end{equation}
For $\mu,\gamma,\delta>0$, integrability at zero requires
$\lambda>\mu\delta$, and the Gaussian tail ensures integrability
at infinity. This density is exact for the effective Stratonovich
model under the stated zero-current boundary condition.
Its use for the full species--resource model is an approximation.

\subsection{Nonlinear detailed balance and homogeneous noise-to-inflow ratios}
\label{app:global-db}
Expanding the derivatives in Eq.~(\ref{eq:fp-stratonovich}) gives
the probability current
\begin{align}
    J_i
    &=F_iP-\frac12\sum_{j,\alpha}
         \mathcal B_{i\alpha}(\partial_j\mathcal B_{j\alpha})P
      -\frac12\sum_jD_{ij}\partial_jP.
    \label{eq:app-nonlinear-current}
\end{align}
Where $D(\mathbf x)$ is invertible, a positive zero-current density
must therefore satisfy
\begin{equation}
    \partial_i\ln P_{\rm st}
    =\sum_j(D^{-1})_{ij}
      \left[2F_j-\sum_{k,\alpha}
        \mathcal B_{j\alpha}\partial_k\mathcal B_{k\alpha}\right].
    \label{eq:app-zero-current-score}
\end{equation}
For a single density to satisfy all these equations, the derivative
with respect to $x_j$ of the $i$th right-hand side must equal the
derivative with respect to $x_i$ of the $j$th right-hand side.
The density must also be normalizable and satisfy the boundary
conditions. The symmetry of $\partial_j\Lambda_i$ alone does not
ensure this: both $D^{-1}$ and derivatives of the noise amplitudes
enter Eq.~(\ref{eq:app-zero-current-score}).

If $\omega_\alpha^2/\lambda_\alpha=\kappa>0$ for every resource,
Eq.~(\ref{eq:app-dl-ratio}) gives, at every abundance state,
\begin{equation}
    \mathbf d_i(\mathbf x)=\sqrt\kappa\,\boldsymbol\ell_i(\mathbf x),
    \qquad \overline D(\mathbf x)=\kappa L(\mathbf x).
    \label{eq:app-Dbar-prop}
\end{equation}
This proportionality does not generally make the nonlinear
zero-current equations compatible. At stable nondegenerate
coexistence, however, substituting
$\mathcal A^\ast=\gamma X^\ast L^\ast$ and
$D^\ast=\kappa X^\ast L^\ast X^\ast$ into the Lyapunov equation
gives
\begin{equation}
    \Sigma=\frac{\kappa}{2\gamma}X^\ast,
    \qquad\widetilde\Sigma=\frac{\kappa}{2\gamma}I_N.
    \label{eq:app-diagonal-sigma}
\end{equation}
Thus all off-diagonal covariances, and all defined pairwise Pearson
correlations, vanish in the linearized approximation. This result
does not assert exact decorrelation or detailed balance of the
nonlinear process.

\subsection{Detailed balance of the linearized dynamics: operator alignment}
\label{app:linear-db}
At stable coexistence with nonsingular covariance $\Sigma$, the
linearized stationary density is Gaussian:
\begin{equation}
    P_{\rm st}(\delta\mathbf x)
    =\frac{\exp[-\delta\mathbf x^T\Sigma^{-1}\delta\mathbf x/2]}
           {(2\pi)^{N/2}\sqrt{\det\Sigma}}.
\end{equation}
Its probability current is
\begin{equation}
    \mathbf J_{\rm st}
    =-\left[\mathcal A^\ast-\frac12D^\ast\Sigma^{-1}\right]
       \delta\mathbf x\,P_{\rm st}.
    \label{eq:app-linear-current}
\end{equation}
Detailed balance means that this current vanishes everywhere.
Consequently,
\begin{equation}
    \mathbf J_{\rm st}=0
    \quad\Longleftrightarrow\quad
    \mathcal A^\ast\Sigma=\frac12D^\ast.
    \label{eq:app-db-chain}
\end{equation}
We now express this condition using the abundance-rescaled matrices
of the main text. Multiplication on both sides by $(X^\ast)^{-1/2}$
gives
\begin{equation}
    \widetilde{\mathcal A}^\ast\widetilde\Sigma
    =\frac12\widetilde D^\ast,
    \qquad
    \widetilde\Sigma
    =\frac12(\widetilde{\mathcal A}^\ast)^{-1}\widetilde D^\ast.
\end{equation}
The matrices $\widetilde{\mathcal A}^\ast$ and
$\widetilde D^\ast$ are symmetric. The last product is therefore
symmetric precisely when these matrices commute:
\begin{equation}
    [\widetilde{\mathcal A}^\ast,\widetilde D^\ast]=0.
    \label{eq:app-align}
\end{equation}
Conversely, when they commute, the displayed $\widetilde\Sigma$
solves the rescaled Lyapunov equation and gives zero current.
Thus the alignment condition in the main text is equivalent to
detailed balance of the linearized process. In the original
abundance coordinates it gives
\begin{equation}
    \Sigma=\frac12(\mathcal A^\ast)^{-1}D^\ast.
\end{equation}
Alignment alone does not imply zero species covariances: its common
eigenvectors generally combine several species. The stronger
condition $\overline D^\ast=\kappa L^\ast$ gives the diagonal
covariance in Eq.~(\ref{eq:app-diagonal-sigma}).

\subsection{Lagged covariance and detailed balance}
For the stationary linearized dynamics, define the lagged
cross-covariance by
\begin{equation}
    \mathcal C(t)
    =\langle\delta\mathbf x(t)\delta\mathbf x(0)^T\rangle
    =e^{-\mathcal A^\ast t}\Sigma,
    \qquad t\geq0.
\end{equation}
Differentiating at zero lag and using the Lyapunov equation gives
\begin{equation}
    \left.\frac{d}{dt}[\mathcal C(t)-\mathcal C(t)^T]
    \right|_{t=0^+}
    =\Sigma(\mathcal A^\ast)^T-\mathcal A^\ast\Sigma
    =D^\ast-2\mathcal A^\ast\Sigma.
    \label{eq:app-leadlag}
\end{equation}
This matrix vanishes precisely when the linearized process satisfies
detailed balance. A nonzero entry therefore identifies an asymmetry
between the two corresponding lagged covariances. If Pearson
normalization is used, entry $ij$ on both sides must be divided by
$\sqrt{\Sigma_{ii}\Sigma_{jj}}$.

\subsection{Resource-level sufficient condition for alignment}
Using the resource-use vectors introduced in the main text,
\begin{equation}
    \mathbf v^\alpha
    =\frac{(r_1^\alpha,\ldots,r_N^\alpha)^T}{h_\alpha^\ast},
    \qquad q_\alpha=\frac{\omega_\alpha^2}{\lambda_\alpha},
\end{equation}
we have
\begin{equation}
    L^\ast=\sum_\alpha\lambda_\alpha
        \mathbf v^\alpha(\mathbf v^\alpha)^T,
    \qquad
    \overline D^\ast=\sum_\alpha\lambda_\alpha q_\alpha
        \mathbf v^\alpha(\mathbf v^\alpha)^T.
\end{equation}
Consequently,
\begin{align}
    &L^\ast X^\ast\overline D^\ast-\overline D^\ast X^\ast L^\ast
    \nonumber\\
    &\quad=\sum_{\alpha,\beta}\lambda_\alpha\lambda_\beta
      (q_\beta-q_\alpha)
      [(\mathbf v^\alpha)^T X^\ast\mathbf v^\beta]
      \mathbf v^\alpha(\mathbf v^\beta)^T.
    \label{eq:app-align-resolved}
\end{align}
A sufficient condition for this expression to vanish is
\begin{equation}
    (q_\alpha-q_\beta)
    \sum_i x_i^\ast r_i^\alpha r_i^\beta=0
    \quad\text{for every }\alpha,\beta,
    \label{eq:app-guild-condition}
\end{equation}
which is Eq.~(\ref{eq:resource_alignment_condition}).
When the resource-use vectors $\mathbf v^\alpha$ are linearly
independent, Eq.~(\ref{eq:app-guild-condition}) is also necessary.
When they are dependent, terms in Eq.~(\ref{eq:app-align-resolved})
can cancel without this condition holding for every resource pair.
Independence of the species' preference vectors is a different
condition and does not establish this converse.

At interior coexistence, $x_i^\ast>0$ and $r_i^\alpha\geq0$, so
$\sum_i x_i^\ast r_i^\alpha r_i^\beta=0$ precisely when no species
co-utilizes the two resources. Equation~(\ref{eq:app-guild-condition})
therefore requires equal noise-to-inflow ratios within each connected
resource-use module. When the resource-use columns are dependent,
heterogeneous ratios within a module can still be compatible with
alignment, as in the exchange-symmetric private/shared-resource example.

\section{Solution of the Lyapunov equation by eigenmode decomposition}
\label{app:lyapunov-modal-solution}
For the linearized abundance dynamics
\begin{equation}
    d\delta\mathbf x=-\mathcal A^\ast\delta\mathbf x\,dt
                     +\mathcal B^\ast d\mathbf W,
    \label{eq:app-linear-langevin}
\end{equation}
with
$\langle\boldsymbol\xi(t)\boldsymbol\xi(t')^T\rangle
=I_S\delta(t-t')$, where $I_S$ is the indentity matrix with S components, and $D^\ast=\mathcal B^\ast(\mathcal B^\ast)^T$.
At stable, nondegenerate interior coexistence,
\begin{equation}
    \mathcal A^\ast\Sigma+\Sigma(\mathcal A^\ast)^T=D^\ast,
    \label{eq:app-lyapunov}
\end{equation}
whose unique solution is
\begin{equation}
    \Sigma=\int_0^\infty e^{-\mathcal A^\ast t}
              D^\ast e^{-(\mathcal A^\ast)^Tt}\,dt.
    \label{eq:app-integral-covariance}
\end{equation}
No independent diagonalizability assumption is needed here as
Eq.~(\ref{eq:A_symmetrized}) shows that $\mathcal A^\ast$ is similar
to a symmetric matrix. Let $\mathbf v_k$ be an orthonormal eigenbasis
of $\widetilde{\mathcal A}^\ast$, with eigenvalues $\theta_k>0$.
The right and left eigenvectors of $\mathcal A^\ast$ can be chosen as
\begin{equation}
    \mathbf u_k=(X^\ast)^{1/2}\mathbf v_k,
    \qquad \mathbf w_k=(X^\ast)^{-1/2}\mathbf v_k.
\end{equation}
They satisfy
\begin{equation}
    \mathbf w_k^T\mathbf u_m=\delta_{km},
    \qquad I_N=\sum_k\mathbf u_k\mathbf w_k^T,
\end{equation}
and hence
\begin{align}
    e^{-\mathcal A^\ast t}
    &=\sum_k e^{-\theta_k t}\mathbf u_k\mathbf w_k^T,\\
    e^{-(\mathcal A^\ast)^Tt}
    &=\sum_m e^{-\theta_m t}\mathbf w_m\mathbf u_m^T.
\end{align}
Substituting in Eq.~(\ref{eq:app-integral-covariance}) gives
\begin{align}
    \Sigma
    &=\sum_{k,m}(\mathbf w_k^TD^\ast\mathbf w_m)
      \mathbf u_k\mathbf u_m^T
      \int_0^\infty e^{-(\theta_k+\theta_m)t}\,dt
    \nonumber\\
    &=\sum_{k,m}
      \frac{\mathbf w_k^TD^\ast\mathbf w_m}{\theta_k+\theta_m}
      \mathbf u_k\mathbf u_m^T.
    \label{eq:app-modal-covariance}
\end{align}
Defining $\mathbf f_k=\sum_i w_{k,i}x_i^\ast\mathbf d_i^\ast$ yields
$\mathbf w_k^TD^\ast\mathbf w_m=\mathbf f_k\cdot\mathbf f_m$ and
recovers Eq.~(\ref{eq:corr_modes_geometric}). This derivation requires
stability, but not alignment of relaxation and forcing.
Alignment further makes these modal forcing overlaps diagonal in a
common eigenbasis.

\subsection{Explicit two-species covariance}
\label{app:two-species-covariance}
For two species, the diagonal components of
Eq.~(\ref{eq:app-lyapunov}) give
\begin{align}
    \Sigma_{11}
    &=\frac{x_1^\ast\overline D_{11}^\ast}{2\gamma L_{11}^\ast}
      -\frac{L_{12}^\ast}{L_{11}^\ast}\Sigma_{12},\\
    \Sigma_{22}
    &=\frac{x_2^\ast\overline D_{22}^\ast}{2\gamma L_{22}^\ast}
      -\frac{L_{12}^\ast}{L_{22}^\ast}\Sigma_{12}.
    \label{eq:app-two-species-variances}
\end{align}
Substitution into its off-diagonal component yields
\begin{align}
    &\gamma(x_1^\ast L_{11}^\ast+x_2^\ast L_{22}^\ast)
    \frac{L_{11}^\ast L_{22}^\ast-(L_{12}^\ast)^2}
         {L_{11}^\ast L_{22}^\ast}\Sigma_{12}
    \nonumber\\
    &\qquad=x_1^\ast x_2^\ast
    \left[\overline D_{12}^\ast
    -\frac{L_{12}^\ast}{2}
      \left(\frac{\overline D_{11}^\ast}{L_{11}^\ast}
           +\frac{\overline D_{22}^\ast}{L_{22}^\ast}\right)\right].
\end{align}
Solving for $\Sigma_{12}$ gives Eq.~(\ref{eq:cov2}) and its positive
prefactor $K$. The positivity follows from $x_i^\ast>0$, $\gamma>0$,
and $\det L^\ast>0$ at nondegenerate coexistence. The diagonal
expressions above provide the variances needed to convert the
covariance prediction into a Pearson coefficient, Eq.~(\ref{eq:pearson_th}). This is an exact
solution of the linearized effective model, subject to the
approximations used in deriving that model from the full dynamics.

\acknowledgments
We acknowledge S. Kuehn, A. Goyal, N. Shnerb, M. Barbier, D. R. Amor and V. Peris for important discussions regarding correlations and environmental fluctuations.  R.C.L, M.S. and M.A.M. have been supported  by Grant No. PID2023-149174NB-I00 financed by the Spanish Ministry and Agencia Estatal de Investigación MICIU/AEI/10.13039/501100011033 and ERDF  funds, M.S. by Daniel R. Amor (ÉNS-PSL) through the grant ANR-22-CPJ2-0064-01 and by the Human Frontier Science Program (HFSP) Postdoctoral Fellowship LT0022/2025-L. J.G. acknowledges support by Fondo Italiano per la Scienza - FIS (CUP J53C23002290001)

\bibliography{consumer.bib}

\end{document}